\PassOptionsToPackage{colorlinks=true,urlcolor=blue,anchorcolor=blue,citecolor=blue,filecolor=blue,linkcolor=blue,menucolor=blue,linktocpage=true,pdfproducer=medialab,pdfa=true,breaklinks=true,urlcolor=magenta,citecolor=blue}{hyperref}
\documentclass[a4paper,11pt]{article}
\usepackage{jheppub} 
\usepackage{lineno}

\usepackage{amsmath}
\usepackage[english]{babel}
\usepackage[utf8]{inputenc}
\usepackage{multirow}
\usepackage{amssymb}
\usepackage{bbold}
\usepackage{slashed}
\usepackage{subfigure}
\usepackage[colorlinks=true,
breaklinks=true,
urlcolor=magenta,
citecolor=blue]{hyperref}
\usepackage[usenames,dvipsnames]{color}
\usepackage{appendix}
\usepackage{braket,bm}
\usepackage{multirow}
\usepackage{enumitem}
\usepackage{color}
\usepackage{cancel}
\usepackage{dsfont}
\usepackage{orcidlink}
\usepackage{mathrsfs}
\usepackage{latexsym}
\usepackage{graphicx}
\usepackage{indentfirst}
\usepackage{bbm}
\usepackage{booktabs}
\usepackage{threeparttable}

\newcommand{\be}{\begin{equation}} \newcommand{\ee}{\end{equation}}
\newcommand{\ba}{\begin{array}{c}} \newcommand{\ea}{\end{array}}
\newcommand{\bea}{\begin{eqnarray}} \newcommand{\eea}{\end{eqnarray}}

\newcommand{\mn}{m}

\newcommand{\lamb}{\Lambda}

\newcommand{\Li}{\mathrm{Li}}

\allowdisplaybreaks

\graphicspath{{fig/}}

\title{Analytic chiral two-loop representation of the pion-nucleon sigma term}

\author[a,b]{Han-Xue~Chen,}
\emailAdd{chenhanxue@hnu.edu.cn}
\author[c,d,e]{Feng-Kun~Guo,}
\emailAdd{fkguo@itp.ac.cn}
\author[f,a]{Ze-Rui~Liang,}
\emailAdd{liangzr@hebtu.edu.cn}
\author[g,h]{Ulf-G.~Mei{\ss}ner}
\emailAdd{meissner@hiskp.uni-bonn.de}
\author[a,b]{and De-Liang~Yao}
\emailAdd{yaodeliang@hnu.edu.cn}

\affiliation[a]{School of Physics and Electronics, Hunan University, Changsha 410082, China}

\affiliation[b]{Hunan Provincial Key Laboratory of High-Energy Scale Physics and Applications,\\ Hunan University, Changsha 410082, China}

\affiliation[c]{Institute of Theoretical Physics, Chinese Academy of Sciences, Beijing 100190, China}

\affiliation[d]{School of Physical Sciences, University of Chinese Academy of Sciences, Beijing 100049, China}

\affiliation[e]{Southern Center for Nuclear-Science Theory (SCNT), Institute of Modern Physics, Chinese Academy of Sciences, Huizhou 516000, China}

\affiliation[f]{College of Physics and Hebei Key Laboratory of Photophysics Research and Application, Hebei Normal University, Shijiazhuang, Hebei 050024, China}

\affiliation[g]{Helmholtz-Institut f\"ur Strahlen- und Kernphysik, Bethe Center for Theoretical Physics and Cluster of Excellence -- Color meets Flavor, Universit\"at Bonn, D-53115 Bonn, Germany}

\affiliation[h]{Peng Huanwu Collaborative Center for Research and Education, International Institute for Interdisciplinary and Frontiers, Beihang University, Beijing 100191, China}

\abstract{We derive the pion-nucleon sigma term directly from the forward isoscalar-scalar nucleon matrix element within the framework of relativistic baryon chiral perturbation theory up to $\mathcal{O}(p^5)$, which is the leading two-loop order. Analytic expressions for the $13$ two-loop master integrals are obtained by solving differential equations that are constructed in canonical form with uniform transcendentality. 
Using these analytic expressions, we verify the validity of the extended-on-mass-shell scheme and confirm that the chiral power counting is preserved. 
The resulting analytical representation enables chiral extrapolation of existing and future lattice QCD data, incorporating the $\pi\pi$ rescattering effect that first appears at two-loop level, thus allowing for a reliable determination of the sigma term at the physical point.}

\begin{document}
\maketitle
\flushbottom
\section{Introduction}

The pion-nucleon sigma term ($\sigma_{\pi N}$) is an important quantity in both particle and nuclear physics; see, e.g., ref.~\cite{Alarcon:2021dlz} for a historical review and ref.~\cite{Hoferichter:2025ubp} for the present status. It characterizes the internal scalar structure of the nucleon and quantifies the contribution of the light-$u$ and $d$ quark masses to the nucleon mass~\cite{Reya:1974gk}. Through the Feynman-Hellmann theorem (FHT)~\cite{Hellmann:1937,Feynman:1939zza}, this quantity is expressed as the derivative of the nucleon mass with respect to the quark masses~\cite{Feynman:1939zza}, thereby providing a direct probe into the explicit chiral symmetry breaking within quantum chromodynamics (QCD). It also governs the density dependence of the chiral condensate in nuclear matter and is therefore closely related to the restoration of chiral symmetry in dense environments. Consequently, it provides essential input for understanding the properties of nuclear matter as well as the phase structure of QCD at finite baryon density~\cite{Cohen:1991nk,Weise:2012yv}. In addition, $\sigma_{\pi N}$ is the dominant source of hadronic uncertainty affecting the elastic scattering cross section between (supersymmetric) dark matter and nucleons~\cite{Ellis:2008hf,Beane:2013kca,Hoferichter:2016nvd}. Hence, a precise determination of $\sigma_{\pi N}$ is also crucial for interpreting data from current and future direct detection searches of dark matter.

Over the past decades, the value of $\sigma_{\pi N}$ has been extensively investigated within the framework of baryon chiral perturbation theory (BChPT)~\cite{Bernard:1995dp,Scherer:2012xha}. To address the notable power counting breaking (PCB) problem~\cite{Gasser:1987rb}, early studies were conducted in BChPT using heavy baryon (HB) approach~\cite{Jenkins:1990jv, Bernard:1992qa}. For instance, in the SU(3) BChPT framework, the one-loop corrections to the nucleon mass and the subsequent extraction of $\sigma_{\pi N}$ were explored up to $\mathcal{O}(p^4)$~\cite{Borasoy:1996bx}. However, the HB expansion often suffers from poor convergence in the SU(3) sector and modifies singularity structures
required for a precise description of the scalar form factor.\footnote{Note that these latter type of corrections can easily be implemented in the heavy baryon approach by incorporating the finite baryon mass through including the next-to-leading term in the fermion propagator, see e.g.~\cite{Bernard:1993ry}.} To restore the relativistic effects while maintaining a proper power-counting rule, various prescriptions have been developed. One such scheme is infrared regularization (IR), proposed by Becher and Leutwyler~\cite{Becher:1999he}, which decomposes loop integrals into an infrared-singular part that obeys chiral power counting and a regular part that is entirely dropped. This approach enabled one-loop calculations of $\pi N$ scattering amplitude~\cite{Becher:2001hv,Mai:2009ce,Alarcon:2011kh} and $\sigma_{\pi N}$ within a fully relativistic framework. 
Nevertheless, discarding the whole regular part spoils the original analyticity, not only giving rise to an unphysical $u$-channel cut~\cite{Becher:1999he,Ellis:1997kc} but also leading to a large violation of the Goldberger-Treiman relation~\cite{Alarcon:2011kh}. Subsequently, the extended-on-mass-shell (EOMS) scheme was developed~\cite{Fuchs:2003qc} and widely adopted as an alternative to the IR scheme, as it avoids spurious singularities and yields better convergence in many phenomenological applications~\cite{Geng:2013xn}. For more general discussions of these schemes, see refs.~\cite{Bernard:2007zu,Meissner:2022cbi,Meissner:2024ona}. 
Significant progress in the determination of $\sigma_{\pi N}$ was made by calculating the $\pi N$ scattering in the covariant BChPT using the EOMS renormalization scheme, which enabled a systematic extraction of $\sigma_{\pi N}$ at $\mathcal{O}(p^3)$~\cite{Alarcon:2011zs} and at $\mathcal{O}(p^4)$~\cite{Chen:2012nx}. This relativistic treatment was also applied to the SU(3) baryon octet masses, which ensured a reliable chiral expansion of the baryon masses~\cite{Lehnhart:2004vi,Ren:2012aj} and relevant sigma terms~\cite{Alarcon:2012nr,Ren:2014vea,Lutz:2014oxa}. Furthermore, the theoretical calculation was substantially improved by the explicit inclusion of the $\Delta(1232)$ resonances~\cite{Alvarez-Ruso:2013fza,Yao:2016vbz} or decuplet baryons~\cite{Geng:2011wq} within the covariant framework.

Despite the success of the one-loop covariant framework, the pursuit of higher accuracy in determining $\sigma_{\pi N}$ requires extending the calculation to two-loop order. Two-loop calculations in chiral perturbation theory (ChPT) are well established in the mesonic sector, e.g., for pion-pion scattering~\cite{Bijnens:1995yn} and pion polarizability~\cite{Burgi:1996mm}; see ref.~\cite{Bijnens:2006zp} for a comprehensive review. In contrast, analogous calculations in the baryon sector remain scarce, owing to the presence of the nucleon mass as an additional large scale, which complicates both the power counting and the evaluation of multi-loop integrals involving more than one mass scale. Two-loop investigations in the baryon sector were first devoted to the nucleon mass, using the HB formalism~\cite{McGovern:1998tm}, the IR prescription~\cite{Schindler:2006ha,Schindler:2007dr}, and the EOMS scheme~\cite{Conrad:2024sla,Chen:2024twu,Liang:2025cjd}. 
An attempt was also made for the nucleon axial-vector coupling~\cite{Bernard:2006te}, albeit through the renormalization group methods; this has since been updated within the EOMS scheme~\cite{Bernard:2025gto}.
Building upon ref.~\cite{Liang:2025cjd}, a subsequent study performed a two-loop extraction of $\sigma_{\pi N}$~\cite{Liang:2025adz} by applying the FHT. This study demonstrated that the two-loop chiral corrections, which incorporate $\pi\pi$ rescattering effects, are essential for reconciling the long-standing tension between $N_f=2+1$ lattice QCD results~\cite{Agadjanov:2023efe,FlavourLatticeAveragingGroupFLAG:2024oxs} and phenomenological Roy-Steiner equation determination~\cite{Hoferichter:2015dsa,Hoferichter:2015hva}. However, the two-loop extraction of $\sigma_{\pi N}$ suffers from the time-consuming numerical computation of the involved two-loop integrals using \texttt{AMFlow}~\cite{Liu:2022chg}, preventing the efficient extrapolation of modern lattice QCD data. An analytic two-loop chiral representation of $\sigma_{\pi N}$ would resolve this issue. 

Traditional approaches to constructing analytic representation include direct integration in Feynman/Schwinger parameter space~\cite{Feynman:1949zx,Schwinger:1951nm,Panzer:2014caa}, Mellin-Barnes (MB) representations~\cite{Boos:1990rg,Tausk:1999vh,Smirnov:1999gc} (for a recent detailed review of this framework and an application in ChPT, see ref.~\cite{Ananthanarayan:2025rti}), dispersion relations~\cite{Remiddi:1981hn,Bauberger:1994hx}, among others. 
While these approaches are historically important, they often encounter practical bottlenecks. For instance, direct integration is frequently hindered by the ``curse of dimensionality" in multi-loop cases, while MB representations can lead to intractable nested contour integrals that become increasingly difficult to evaluate at higher orders in $\epsilon=(4-d)/2$, with $d$ the space-time dimension, in dimensional regularization for multi-scale problems. 
The modern landscape of high-precision amplitude calculation is dominated by the method of differential equations (DEs)~\cite{Kotikov:1990kg,Kotikov:1991pm,Gehrmann:2000xj}, applied after the reduction of loop integrals to master integrals via integration-by-parts (IBP) identities~\cite{Laporta:2000dsw}. 
In Henn's canonical formulation~\cite{Henn:2013pwa}, one seeks a basis of master integrals $\boldsymbol{F}$ whose differential system takes the form of eq.~\eqref{eq.DEs.good.form} given later. In this basis the $\epsilon$-dependence factorizes completely from the kinematics, so that the solution is organized as a systematic $\epsilon$ expansion whose coefficients are pure iterated integrals of $d\log$ forms, i.e.\ multiple polylogarithms (MPLs) of uniform transcendental weight. Equivalently, these functions admit an iterated-integral representation as the generalised (Goncharov) polylogarithms (GPLs)~\cite{Goncharov:1998kja,Goncharov:2001iea}. The vast majority of existing work focuses on massless processes, such as the landmark two-loop calculation for Bhabha scattering~\cite{Henn:2013woa} and the recent multi-loop computations for five- and six-point scattering~\cite{Chicherin:2025mvc,Henn:2025xrc}. However, precision phenomenology in hadron physics usually requires the inclusion of internal masses. The present analytic two-loop calculation of $\sigma_{\pi N}$ is a prominent example in which mass scales cannot be neglected. Compared with the massless case, massive integrals are considerably more difficult, owing to the presence of square-root branch points. Nevertheless, with suitable variable transformations that rationalize the algebraic roots, a broad class of massive multi-loop integrals remains analytically accessible within the polylogarithmic sector.

In this work, we present the first calculation of the $\sigma_{\pi N}$ directly from the nucleon scalar form factor at zero momentum transfer within BChPT up to the leading two-loop order. All the involved two-loop integrals are reduced to a set of 13 master integrals via the algorithm of IBP reduction~\cite{Laporta:2000dsw,Guan:2024byi,Smirnov:2025prc}. 
Using the same set of master integrals, we verify the resulting chiral expression for $\sigma_{\pi N}$ against the result in ref.~\cite{Liang:2025adz}, which is derived from the two-loop nucleon mass~\cite{Liang:2025cjd} via FHT. After passing to a canonical basis, we solve the canonical DEs and obtain the master integrals analytically up to the desired order in $\epsilon$. 
The results are expressed in terms of GPLs, which are portable and can be evaluated efficiently and to high precision. In particular, the analytic two-loop master integrals make it straightforward to identify the ultraviolet (UV) divergences and PCB terms, obviating the need for the method of dimensional counting analysis (DCA)~\cite{Gegelia:1999qt}. Consequently, we renormalize the $\sigma_{\pi N}$ using the $\overline{\rm MS}-1$ subtraction scheme and remove the PCB terms within the EOMS scheme. This yields the first analytic two-loop chiral expression for $\sigma_{\pi N}$, which can be used for a reliable chiral extrapolation of lattice QCD data in future.

The manuscript is organized as follows. Section~\ref{sec.chpt} specifies the chiral effective Lagrangians required for the two-loop  BChPT calculation of $\sigma_{\pi N}$ and presents the tree-level, one-loop, and two-loop contributions of all relevant Feynman diagrams up to $\mathcal{O}(p^5)$. Section~\ref{sec.analytic.MIs} is devoted to the derivation of analytic expressions for the two-loop master integrals. The canonical basis and the DEs are constructed in section~\ref{sec.DEs}, and the analytic solutions are obtained in section~\ref{sec.sol}. The renormalization of $\sigma_{\pi N}$ at $\mathcal{O}(p^5)$ is detailed in section~\ref{sec.renor}. Section~\ref{sec.num} compares the analytic results with the numerical ones obtained using \texttt{AMFlow}~\cite{Liu:2022chg} and with the previous FHT evaluation~\cite{Liang:2025adz}, and examines the chiral convergence as well as the magnitude of the individual two-loop contributions. Our summary and outlook are given in section~\ref{sec.summary}. Technical details are collected in the appendices, including the definitions of the one- and two-loop integrals and the explicit one-loop expressions (appendix~\ref{sec.app.ints}), the relations between the dot-basis master integrals and the canonical basis (appendix~\ref{sec.app.relations}), and the PCB subtraction terms for the individual one- and two-loop diagrams (appendix~\ref{sec.app.subterms}).

\section{Calculation of the pion-nucleon sigma term in BChPT\label{sec.chpt}}

\subsection{Chiral effective Lagrangians\label{sec.lag}}

The chiral effective Lagrangian relevant to our calculation can be written as
\begin{align}
\mathcal{L}_{\rm eff}= \mathcal{L}_{\pi \pi}^{(2)}+\mathcal{L}_{\pi \pi}^{(4)}+\mathcal{L}_{\pi N}^{(1)}+\mathcal{L}_{\pi N}^{(2)}+\mathcal{L}_{\pi N}^{(3)}+\mathcal{L}_{\pi N}^{(4)}\ ,
\end{align}
where the superscripts indicate the chiral orders. The purely mesonic Lagrangians $\mathcal{L}_{\pi \pi}^{(2)}$ and $\mathcal{L}_{\pi \pi}^{(4)}$ read~\cite{Gasser:1983yg}
\begin{align}
\mathcal{L}_{\pi \pi}^{(2)}&=\frac{F^2}{4}\langle u_{\mu}u^{\mu}+\chi_{+} \rangle \ ,\\
\mathcal{L}_{\pi \pi}^{(4)}&=\frac{1}{8}\ell_4\langle u_{\mu}u^{\mu} \rangle \langle\chi_{+}\rangle+\frac{1}{16}(\ell_3+\ell_4)\langle\chi_+\rangle^2 \ ,
\end{align}
where $F$ is the pion decay constant in the chiral limit, $\ell_3$, $\ell_4$ are two-flavor mesonic low-energy constants (LECs) and $\langle\cdots\rangle$ stands for the trace in flavor space. The chiral building blocks are given by
\begin{align}
    &u_{\mu}=i(u^{\dagger} \partial_{\mu} u - u \partial_{\mu} u^{\dagger})\ , \quad \quad \quad  u=\exp\left(i\frac{\pi^a\tau^a}{2F}\right) \ ,\\
    &\chi_{\pm}=u^{\dagger}\chi u^{\dagger} \pm u \chi^{\dagger} u \ ,\quad \quad \chi=2B_0s=2B_0 {(\hat{m}+ s_0) }\mathbbm{1} \ , \quad  \quad \hat{m}=(m_u+m_d)/2\ ,
\end{align}
where $\pi^a\,(a=1,2,3)$ are the pion fields, $\tau^a\,(a=1,2,3)$ denote the Pauli matrices in isospin space, $B_0$ is a constant related to the scalar singlet quark condensate (in the chiral limit), and $s$ represents the external source, which is split here into a diagonal quark mass matrix and an external field $s_0$ of scalar-isoscalar nature, set to zero after inserting the scalar current. Besides, $\mathbbm{1}$ is the $2\times 2$ identity matrix and $\hat{m}$ is the average of the light $u$- and $d$-quark masses. Throughout this calculation we work in the isospin-symmetry limit, $m_u=m_d$.

The Lagrangians describing pion-nucleon interactions read (we only display the terms relevant to this calculation)~\cite{Fettes:2000gb}
\begin{align}
    \mathcal{L}_{\pi N}^{(1)}&=\bar{N}\left[i \slashed{D}-m-\frac{1}{2}g\slashed{u}\gamma_5\right]N\ ,\\
    \mathcal{L}_{\pi N}^{(2)}&=\bar{N}\left[c_1\langle\chi_+\rangle-\frac{c_2}{4m^2}\langle u^{\mu}u^{\nu}\rangle(D_{\mu}D_{\nu}+\text{h.c.})+\frac{c_3}{2}\langle u_{\mu}u^{\mu}\rangle-\frac{c_4}{4}\gamma^{\mu}\gamma^{\nu}[u_{\mu},u_{\nu}]\right]N\ ,\\
    \mathcal{L}_{\pi N}^{(3)}&=\bar{N}\left[\frac{d_{16}}{2}\gamma^{\mu}\gamma_5\langle \chi_+ \rangle u_{\mu}+i\frac{d_{18}}{2}\gamma^{\mu}\gamma_5[D_{\mu},\chi_-] \right] N\ ,\\
    \mathcal{L}_{\pi N}^{(4)}&=\bar{N}\left[e_{38}\langle\chi_+\rangle^2
    +\frac{e_{115}}{4}\langle\chi_+^2-\chi_-^2\rangle
    -\frac{e_{116}}{4}(\langle\chi_-^2\rangle-\langle\chi_-\rangle^2+\langle\chi_+^2\rangle-\langle\chi_+\rangle^2)\right]N\ ,
\end{align}
where h.c. denotes hermitian conjugation. The covariant derivative $D_{\mu}$ acting on the nucleon field $N=(p,n)^T$ is defined by 
\begin{align}
D_{\mu}=\partial_{\mu}+\Gamma_{\mu} \ ,\quad\Gamma_{\mu}=\frac{1}{2}(u^{\dagger} \partial_{\mu} u + u \partial_{\mu} u^{\dagger})\ .
\end{align}
Here, $m$ and $g$ denote the nucleon mass and axial-vector coupling constant in the chiral limit, respectively. Furthermore, the parameters $c_i$ ($i=1,2,3,4$), $d_j$ ($j=16,18$) and $e_k$ ($k=38,115,116$) are LECs with mass dimensions GeV$^{-1}$, GeV$^{-2}$ and GeV$^{-3}$, respectively.

\subsection{Pion-nucleon sigma term\label{sec.unrenormalized.st}}

The scalar form factor of the nucleon is defined by
\begin{align}
   \langle N(p_2,s_2)|\hat{m}(\bar{u}u+\bar{d}d)|N(p_1,s_1)\rangle = \bar{u}(p_2,s_2) u(p_1,s_1) \sigma(t)\ , \quad t\equiv(p_2-p_1)^2\ .
\end{align}
where $p_1$ ($p_2$) and $s_1$ ($s_2$) are the momentum and spin of the incoming
(outgoing) nucleon, respectively, and $u(p_1,s_1)$ and $\bar{u}(p_2,s_2)$ the corresponding spinors. The pion-nucleon sigma term, $\sigma_{\pi N}$, is defined as the value of the scalar form factor at zero momentum transfer $t=0$, i.e.,
\begin{align}
   \sigma_{\pi N}=\sigma(t=0)\ .
\end{align}

\begin{figure}[tbh]
    \centering
    \includegraphics[width=0.95\linewidth]{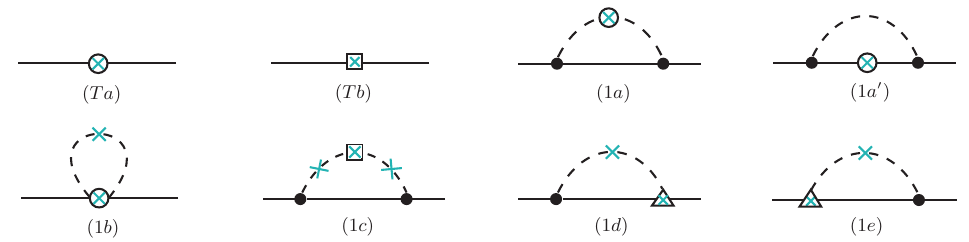}
    \caption{Tree-level and one-loop Feynman diagrams contributing to $\sigma_{\pi N}$ up to $\mathcal{O}(p^5)$. Solid and dashed lines represent nucleons and pions, respectively. The dot, circle, triangle and square are vertices of $\mathcal{O}(p^1)$, $\mathcal{O}(p^2)$, $\mathcal{O}(p^3)$ and $\mathcal{O}(p^4)$, respectively. A cross marks a vertex with an insertion of the scalar current. A diagram with $n$ crossed vertices generates $n$ distinct diagrams. A cross without any circled shapes implies that it is a pure scalar source insertion.
    }
    \label{fig.tree.and.1loop}
\end{figure}

\begin{figure}[tbh]
    \centering
    \includegraphics[width=0.98\linewidth]{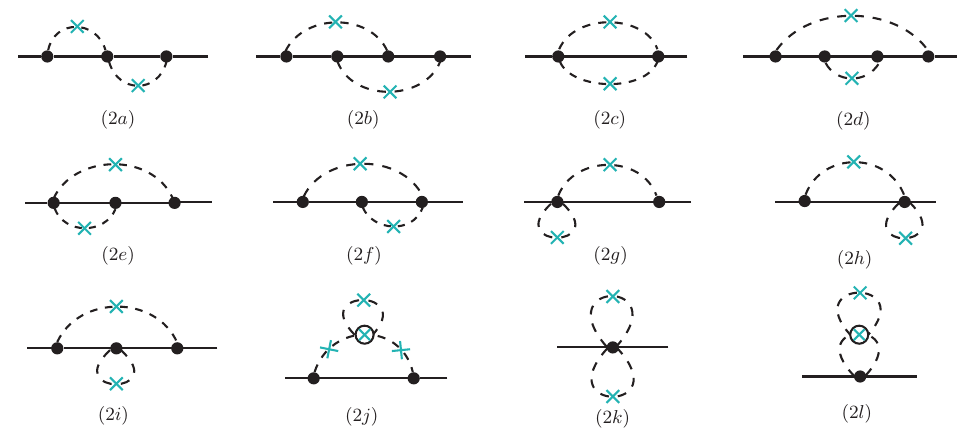}
    \caption{Two-loop Feynman diagrams contributing to $\sigma_{\pi N}$. Same definitions as in figure~\ref{fig.tree.and.1loop}. }
    \label{fig.2loop}
\end{figure}

For the calculation of $\sigma_{\pi N}$ up to $\mathcal{O}(p^5)$, the complete set of required one-particle-irreducible (1PI) diagrams is shown in figure~\ref{fig.tree.and.1loop} (tree-level and one-loop) and figure~\ref{fig.2loop} (two-loop). The symmetry factors $\mathcal{S}$ for the two-loop diagrams are compiled in table~\ref{tab.sym.factor}. In these figures, a cross marks a vertex at which the scalar current can be inserted, and the current is inserted only once per diagram. A diagram with $n$ crossed vertices therefore generates $n$ distinct diagrams. The contributions from the generated diagrams are labeled from top to bottom and from left to right. For example, diagram $(1c)$ contains three crossed vertices, and thus gives three diagrams: the one with insertion at the square vertex is labeled $\sigma_{1c}^{(1)}$, while those at the bare crosses are labeled $\sigma_{1c}^{(2)}$ and $\sigma_{1c}^{(3)}$ from left to right.

\begin{table}[tb]
\centering
\caption{Symmetric factors $\mathcal{S}$ for the two-loop diagrams in figure~\ref{fig.2loop}.\label{tab.sym.factor}}
\begin{tabular}{ccccccccccccc}
\hline
Diagram & $(2a)$ & $(2b)$ & $(2c)$ & $(2d)$ &$(2e)$ &$(2f)$ & $(2g)$ & $(2h)$ & $(2i)$ & $(2j)$ & $(2k)$ & $(2l)$ \\
\hline
$\mathcal{S}$ &$1$ &$1$ & $2$ & $1$ &$1$ & $1$ &$2$ & $2$ & $2$ &$2$ & $4$ & $4$ \\
\hline
\end{tabular}
\end{table}

The contributions from all the 1PI diagrams in figures~\ref{fig.tree.and.1loop} and~\ref{fig.2loop} sum up to
\begin{align}
\label{eq.unren.sigmaT}
\hat{\sigma}_{\pi N}=- 4c_1 M^2 -4 e_m M^4 +{\sigma}_\text{1-loop}+{\sigma}_\text{2-loop} \ ,
\end{align}
where $e_m\equiv e_{115}+e_{116}+8e_{38}$ and $M^2=2B_0\hat{m}$ is the pion mass squared at leading order. The first two terms are tree-level contributions of $\mathcal{O}(p^2)$ and $\mathcal{O}(p^4)$, respectively; ${\sigma}_\text{1-loop}$ and ${\sigma}_\text{2-loop}$ denotes the one-loop and two-loop parts, respectively. The one-loop contribution is given by
\begin{align}
{\sigma}_\text{1-loop}=\sigma_{1a}+\sigma_{1a'}+\sigma_{1b}^{(1)}+\sigma_{1b}^{(2)}+\sigma_{1c}^{(1)}+\sigma_{1c}^{(2)}+\sigma_{1c}^{(3)}+2\sigma_{1d}^{(1)}+2\sigma_{1d}^{(2)}\ ,\label{eq.sigma.1lo}
\end{align}
with the individual terms given below.
\begin{itemize}
    \item Diagram ($1a$):
\begin{align}
\sigma_{1a}=&\,\frac{3 i g^2 M^2 (m+m_N) \kappa}{8 F^2 m_N\left(M^2-(m+m_N)^2\right)} \{- (d-2)(m+m_N) J_{01}+(d-2)m J_{10}
\notag\\
&+(m+m_N) \left[(d-2) m^2- (d-2) (M^2-m_N^2)+2mm_N\right] J_{11}\}\ ,\label{eq.sigma.1a}
\end{align}
\item Diagram ($1a'$):
\begin{align}
    \sigma_{1a'}=\frac{
    3i c_1 g^2 M^2 \kappa}{
    F^2\left(M^2-4m^2\right)
    }
    \{
    2M^2J_{11}\left[M^2-2(d-1)m^2\right] \notag \\
    +\left(2J_{01}-J_{10}\right)
    \left[M^2-4(d-1)m^2\right]
    \}\ ,
\end{align}
\item Diagram ($1b$):
\begin{align}
\sigma_{1b}^{(1)}=&\,\frac{3 i M^2 \kappa }{F^2}\left[2(d-2)c_1-c_2-d c_3 \right] J_{10}\ ,\\
\sigma_{1b}^{(2)}=&\,\frac{12 i c_1 M^2\kappa}{F^2} J_{10}\ ,
\end{align}
\item Diagram ($1c$):
\begin{align}
\sigma_{1c}^{(1)}=&-\frac{3 i g^2 M^2 m \kappa}{2 F^4 \left(M^2-4 m^2\right)}   
\big\{2 \left[2 (d-2) \ell_3 M^2+(d-3) \ell_4 M^2+4 \ell_4 m^2\right]J_{01}
\notag \\ 
&-(d-2)(2 \ell_3+\ell_4)M^2 J_{10}+2\left[2(d-2)\ell_3M^2-4(d-1)\ell_3m^2\right.
\notag\\ 
&\left.+(d-3)\ell_4(M^2-2m^2)\right]M^2J_{11}\big\}\ , \\
\sigma_{1c}^{(2)}=\sigma_{1c}^{(3)}=
&-\frac{3 i g^2 M^4 m\kappa}{8 F^4 \left(M^2-4 m^2\right)^2} \{4 (d-2) \left[(d-3) \ell_3 M^2-2 (d-1) \ell_3 m^2\right. 
\notag \\ 
&\left.-2 \ell_4 \left(M^2-4 m^2\right)\right]J_{01}-(d-2)  \left[(3d-8) \ell_3 M^2+4 (3-2d) \ell_3 m^2 \right. \notag \\
&\left.-4 \ell_4 \left(M^2-4m^2\right)\right]J_{10}+4 \{\ell_3 \left[-4 \left(d^2-4 d+3\right) M^2 m^2\right. 
\notag \\
&\left.+\left(d^2-5 d+6\right) M^4+4 \left(d^2-4 d+3\right) m^4\right]-2 \ell_4 \left(M^2-4 m^2\right) \notag \\ 
&\left[(d-2) M^2-2 (d-1) m^2\right]\} J_{11} \}\ ,
\end{align}
\item Diagram ($1d$, $1e$):
\begin{align}
    \sigma_{1d}^{(1)}=\sigma_{1e}^{(1)}=&\,\frac{3 i(d_{18}-2 d_{16})g M^4 m\kappa}{2F^2(M^2-4m^2)} \{2(d-2)J_{01}-(d-2)J_{10}+2\left[(d-2)M^2\right.
    \notag \\ 
    &\left.-2(d-1)m^2\right]J_{11}\}\ ,\\
    \sigma_{1d}^{(2)}=\sigma_{1e}^{(2)}=&\,\frac{3 i(d_{18}-2 d_{16})g M^2 m\kappa}{F^2}\left[J_{01}+M^2J_{11}\right]\ ,
\end{align}
\end{itemize}
with $d$ the space-time dimension. The overall factor $\kappa$ and the one-loop integrals $J_{\nu_1\nu_2}$ are defined in eqs.~\eqref{eq.kappa} and~\eqref{eq.1lo.ints} of appendix~\ref{sec.app.ints}, respectively. Two remarks are in order. First, the bare nucleon mass $m$ should be regarded as $m_4=m-4c_1M^2-2e_m M^4$, so as to incorporate the $\mathcal{O}(p^2)$ and $\mathcal{O}(p^4)$ mass insertions into the nucleon propagator. Second, $m_4$ must be distinguished from the physical mass $m_N$ in the one-loop $\mathcal{O}(p^3)$ contribution, i.e., in $\sigma_{1a}$ of eq.~\eqref{eq.sigma.1a}. Replacing $m_N$ by $m_4$ would generate an $\mathcal{O}(p^5)$ term, which is of the order of our working accuracy; see section~\ref{sec.renor} for details. For loop contributions at $\mathcal{O}(p^4)$ and beyond, both $m_4$ and $m_N$ can be used.

The two-loop contribution is given by
\begin{align}
{\sigma}_\text{2-loop}=\sigma_{2a}^{(1)}+\sigma_{2a}^{(2)}+\sigma_{2b}^{(1)}+\sigma_{2b}^{(2)}+\cdots+\sigma_{2l}^{(1)}+\sigma_{2l}^{(2)} \ \label{eq.sigma.2lo}
\end{align}
with the individual terms given below.
\begin{itemize}
\item Diagram ($2a$):
\begin{align}
\sigma_{2a}^{(1)} = &\frac{3g^{2}M^{2}\kappa^2}{32F^{4}m\mathcal{S}}\Bigl\{ 16m^{2}I_{10011} +2I_{11000} +16M^{2}m^{2}I_{11011} +2I_{20000} +4m^{2}I_{21{-1}01}\notag\\
&+16M^{2}m^{2}I_{20011}  +4m^{2}I_{21{-1}10} -2I_{210{-1}0} -4m^{2}I_{210{-1}1} -2I_{2100{-1}} \notag\\
&+4M^{2}I_{21000} -8m^{2}I_{21000} -4m^{2}I_{2101{-1}} +16M^{4}m^{2}I_{21011}\Bigr\}\ ,\\
\sigma_{2a}^{(2)} =& \frac{3g^{2}M^{2}\kappa^2}{32F^{4}m\mathcal{S}}\Bigl\{ 16m^{2}I_{01011} +2I_{02000} +16M^{2}m^{2}I_{02011} +2I_{11000} +4m^{2}I_{12{-1}01} \notag\\
&+16M^{2}m^{2}I_{11011} +4m^{2}I_{12{-1}10} -2I_{120{-1}0} -4m^{2}I_{120{-1}1} -2I_{1200{-1}} \notag\\
&+4M^{2}I_{12000} -8m^{2}I_{12000} -4m^{2}I_{1201{-1}} +16M^{4}m^{2}I_{12011}\Bigr\}\ ,
\end{align}
\item Diagram ($2b$):
\begin{align}
\sigma_{2b}^{(1)}=\sigma_{2b}^{(2)}=&-\frac{3 g^4 M^2\kappa^2}{32 m F^4\mathcal{S}}\Bigl\{4 M^4 m^2\left[I_{21011}+I_{21101}+I_{21110}+4m^2I_{21111}\right]
\notag \\ &+4M^2m^2\left[I_{11011}+I_{11101}+I_{11110}+4m^2I_{11111}+I_{20011}+I_{20101}\right. 
\notag \\ &\left.+I_{20110}+4m^2I_{20111}\right]
+(16m^4-4M^2m^2)\left[I_{21001}+I_{21010}\right] \notag  \\
&+(M^2+4m^2)\left[I_{11100}+I_{20100}\right]
+\left[8M^2m^2+M^4-16m^4\right]I_{21100}  
\notag \\
& +4m^2 \left[I_{10011}+I_{10101}+I_{10110} +4m^2I_{10111}-I_{11010}-I_{20001}\right. \notag \\
&\left.-2m^2I_{21-111}+2I_{21000}-2I_{211-10}-2m^2I_{211-11}
-2I_{2110-1} 
\right. \notag \\
&\left.-2m^2I_{2111-1}\right] +I_{10100}-I_{211-1-1}\Bigr\}  \ ,
\end{align} 
\item Diagram ($2c$):
\begin{align}
\sigma_{2c}^{(1)}=\sigma_{2c}^{(2)}=&\,\frac{3M^{2}\kappa^2}{32F^{4}m\mathcal{S}}\Bigl\{ -8I_{10100} +2I_{11000} -8M^{2}I_{11100} +2I_{20000}-8M^{2}I_{20100} \notag\\
& -2I_{210{-1}0} -2I_{2100{-1}} +4M^{2}I_{21000} +8I_{211{-1}{-1}} -8M^{4}I_{21100}\Bigr\}\ ,
\end{align}
    \item Diagram ($2d$):
    \begin{align}
    \sigma_{2d}^{(1)}=&-\frac{9g^4M^2\kappa^2}{32 F^4 m\mathcal{S}} \Bigl\{4M^2m^2\left[M^2I_{21020} +2M^2I_{21110}+4M^2m^2I_{21120}+I_{11020}+2I_{11110}\right. \notag \\ &\left.+4m^2I_{11120}+I_{20020}+2I_{20110}+4m^2I_{20120}-I_{21-120}+2I_{21010}\right]   \notag \\
    &+\left[M^4-8M^2m^2\right]I_{21100}+(M^2-4m^2)\left[I_{20100}+I_{11100}\right]-M^2 I_{21000} \notag \\ 
    &+4m^2\left[I_{10020}+2I_{10110}+4m^2I_{10120}-I_{11-120}+2I_{11010}\right]+I_{10100}-I_{20000} \notag \\ &+I_{2100-1}-I_{211-1-1} \Bigr\}\ ,\\
    \sigma_{2d}^{(2)}=&-\frac{9g^4M^2\kappa^2}{32 F^4 m\mathcal{S}} \Bigl\{4M^2m^2\left[M^2I_{12020} +2M^2I_{12110}+4M^2m^2I_{12120}+I_{02020}+2I_{02110}\right.  \notag \\
    &\left.+4m^2I_{02120}+I_{11020}+2I_{11110}+4m^2I_{11120}-I_{12-120}+2I_{12010}\right]   \notag \\ 
    &+\left[M^4-8M^2m^2\right]I_{12100}+(M^2-4m^2)\left[I_{02100}+I_{11100}\right]-M^2 I_{12000}  \notag \\
    &+4m^2\left[I_{01020}+2I_{01110}+4m^2I_{01120}-I_{02-120}+2I_{02010}\right]+I_{01100}-I_{11000}  \notag \\ &+I_{1200-1}-I_{121-1-1} \Bigr\}\ ,
\end{align}
    \item Diagram ($2e$, $2f$):
\begin{align}
    \sigma_{2e}^{(1)}=\sigma_{2f}^{(1)}=&\,\frac{3g^{2}M^{2}\kappa^2}{32F^{4}m\mathcal{S}}\Bigl\{ 4I_{10100} +16m^{2}I_{10110} +4M^{2}I_{11100}+16M^{2}m^{2}I_{11110} \notag\\
& -2I_{20000} +4M^{2}I_{20100} +16M^{2}m^{2}I_{20110} -4m^{2}I_{21{-1}10} +2I_{2100{-1}} \notag\\
& -2M^{2}I_{21000}+12m^{2}I_{21000} +4m^{2}I_{2101{-1}} -4I_{211{-1}{-1}} -8m^{2}I_{211{-1}0}  \notag\\
&-8m^{2}I_{2110{-1}}+4M^{4}I_{21100} +16M^{4}m^{2}I_{21110}\Bigr\}\ ,\\
    \sigma_{2e}^{(2)}=\sigma_{2f}^{(2)}=&\,\frac{3g^{2}M^{2}\kappa^2}{32F^{4}m\mathcal{S}}\Bigl\{ 4I_{01100} +16m^{2}I_{01110} +4M^{2}I_{02100}+16M^{2}m^{2}I_{02110} \notag\\
& -2I_{11000} +4M^{2}I_{11100} +16M^{2}m^{2}I_{11110} -4m^{2}I_{12{-1}10} +2I_{1200{-1}} \notag\\
&-2M^{2}I_{12000} +12m^{2}I_{12000} +4m^{2}I_{1201{-1}} -4I_{121{-1}{-1}} -8m^{2}I_{121{-1}0}  \notag\\
&-8m^{2}I_{1210{-1}}+4M^{4}I_{12100} +16M^{4}m^{2}I_{12110}\Bigr\} \ ,
\end{align}
    \item Diagram ($2g$, $2h$):
\begin{align}
    \sigma_{2g}^{(1)}=\sigma_{2h}^{(1)}=&-\frac{g^{2}M^{2}\kappa^2}{8F^{4}m\mathcal{S}}\Bigl\{ 2I_{11000} +8m^{2}I_{11010} -2I_{210{-1}0} +2M^{2}I_{21000} \notag\\
&+8M^{2}m^{2}I_{21010}\Bigr\}\ ,\\
\sigma_{2g}^{(2)}=\sigma_{2h}^{(2)}=& -\frac{g^{2}M^{2}\kappa^2}{8F^{4}m\mathcal{S}}\Bigl\{ 2I_{02000} +8m^{2}I_{02010} -2I_{120{-1}0} +2M^{2}I_{12000} \notag\\
&+8M^{2}m^{2}I_{12010}\Bigr\}\ ,
\end{align}
   \item Diagram ($2j$):
\begin{align}
\sigma_{2j}^{(1)}=&\,\frac{g^{2}M^{2}\kappa^2}{16F^{4}m\mathcal{S}}\Bigl\{ 8I_{02000} +32m^{2}I_{02010} +8I_{11000} +32m^{2}I_{11010}-8I_{120{-1}0} \notag\\
& +14M^{2}I_{12000} +56M^{2}m^{2}I_{12010} -8I_{210{-1}0} +8M^{2}I_{21000} +32M^{2}m^{2}I_{21010} \notag\\
&-6M^{2}I_{220{-1}0} +6M^{4}I_{22000} +24M^{4}m^{2}I_{22010}\Bigr\}\ ,\\
 \sigma_{2j}^{(2)}=&-\frac{5g^{2}M^{2}\kappa^2}{16F^{4}m\mathcal{S}}\Bigl\{ 2I_{11000} +8m^{2}I_{11010} -2I_{210{-1}0} +2M^{2}I_{21000} \notag\\
&+8M^{2}m^{2}I_{21010}\Bigr\}\ ,\\
\sigma_{2j}^{(3)}=\sigma_{2j}^{(4)}=&\,\frac{g^{2}M^{2}\kappa^2}{16F^{4}m\mathcal{S}}\Bigl\{ 8I_{11000} +32m^{2}I_{11010} +8I_{20000} +32m^{2}I_{20010}-8I_{210{-1}0} \notag\\
& +14M^{2}I_{21000} +56M^{2}m^{2}I_{21010} -8I_{300{-1}0} +8M^{2}I_{30000} +32M^{2}m^{2}I_{30010} \notag\\
&-6M^{2}I_{310{-1}0} +6M^{4}I_{31000} +24M^{4}m^{2}I_{31010}\Bigr\}\ ,
\end{align}
    \item Diagram ($2i$, $2k$, $2l$):
\begin{align}
\sigma_{2i}^{(1)}=\sigma_{2i}^{(2)}=\sigma_{2k}^{(1)}=\sigma_{2k}^{(2)}=\sigma_{2l}^{(1)}=\sigma_{2l}^{(2)}= 0 \ .
\end{align}
\end{itemize}
All the two-loop integrals appearing in the $\sigma_{\pi N}$ can be systematically reduced to a minimal set of master integrals by exploiting the IBP identities~\cite{Tkachov:1981wb,Chetyrkin:1981qh}. After the IBP reduction~\cite{Smirnov:2019qkx}, the two-loop contributions can be expressed in terms of $13$ linearly independent master integrals,
\begin{align}
\boldsymbol{I}=\{&I_{00101},\ I_{00111},\ I_{01101},\ I_{10001},\ I_{10101},\ I_{10111},\ I_{11000},\ I_{11001},\ \notag\\  &I_{11011},\ I_{11100},\ I_{11101},\ I_{11111},\ I_{21100}\} \ . \label{eq.master.int.Is}
\end{align}
In fact, four of the $13$ integrals, namely those with vanishing third subscript, are separable and can hence each be written as a product of two one-loop integrals. Note that here the so-called dot-basis is chosen, within the Laporta algorithm~\cite{Laporta:2000dsw}, to avoid irreducible scalar products with negative $\nu_i$ indices (c.f. eq.~\eqref{eq.def.tlo.int}), albeit at the cost of allowing positive indices larger than one. Such a choice is particularly well suited for performing two-loop EOMS renormalization via DCA~\cite{Gegelia:1999qt}, as elaborated in ref.~\cite{Liang:2025adz}. Nevertheless, here we are going to perform the renormalization of $\sigma_{\pi N}$ by deriving the analytical expressions of the master integrals through DEs, rather than DCA.

\section{Analytic expressions for the two-loop master integrals\label{sec.analytic.MIs}}

\subsection{The canonical basis and differential equations\label{sec.DEs}}
\begin{figure}[ht]
    \centering
    \includegraphics[width=0.95\linewidth]{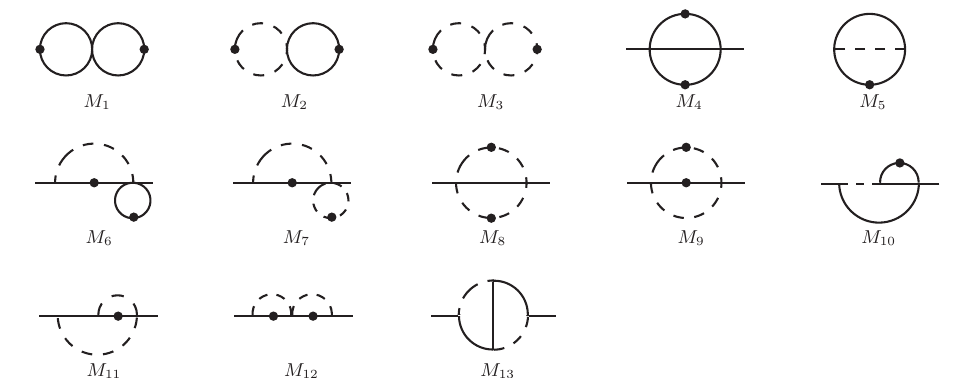}
    \caption{Graphical representation of the $13$ master integrals $M_i$ ($i=1,\cdots,13$). The solid and dashed lines represent nucleon and pion propagators, respectively. Thick dots indicate doubled propagators. External momenta are incoming from the left and outgoing to the right.}
    \label{fig3}
\end{figure}

For vanishing momentum transfer, $q=p_2-p_1=0$, one has $p=p_1=p_2$ and hence $p^2=m^2$. Consequently, the two-loop integrals defined in eq.~\eqref{eq.def.tlo.int} depend only on the pion and nucleon masses, $M$ and $m$. Moreover, since the integrals are invariant under dilatations, they can be expressed as functions of the single dimensionless parameter 
\begin{align}
x=M^2/m^2 \ ,
\end{align}
subject to normalizations by appropriate powers of $m^2$. These two-loop integrals can eventually be reduced to $13$ independent master integrals, such as those given in eq.~\eqref{eq.master.int.Is}. Nevertheless, the choice of the master-integral basis is not unique. Here, we choose a new set, instead of eq.~\eqref{eq.master.int.Is}, which is more appropriate for constructing simple DEs,
\begin{align}
    \boldsymbol{M}=\{M_1,M_2,\cdots,M_{13}\}^T\ ,
\end{align}
where the entries are defined by
\begin{align}
    M_1 &= I_{00022}\ ,\notag\\
    M_2 &= I_{20002}\ , \notag\\
    M_3 &= I_{22000}\ , \notag\\
    M_4 &= m^2 I_{00122}\ , \notag\\
    M_5 &= (1-\epsilon)I_{10102}\ , \notag\\
    M_6 &= m^2 I_{10022}\ , \notag\\
    M_7 &= m^2I_{12020}\ , \notag\\
    M_{8} &= m^2 I_{22100}\ ,\notag\\
    M_{9} &= m^2 I_{21200}\ ,\notag\\
    M_{10} &= m^2(1-2\epsilon)I_{10112}\ ,\notag\\
    M_{11} &= m^2(1-2\epsilon)I_{11210}\ ,\notag\\
    M_{12} &= m^4I_{11022}\ ,\notag\\
    M_{13} &= m^2(1-2\epsilon)\epsilon I_{11111}\ .\label{eq.MIs.M13s}
\end{align}
The factors on the right-hand side of eq.~\eqref{eq.MIs.M13s} are multiplied to ensure that the MIs possess the same mass dimension and are linear in $\epsilon$. The graphical representation of the master integrals is given in figure~\ref{fig3}. The resulting DEs of the master integrals read
\begin{align}
\frac{{\rm d} M_1}{{\rm d}x}=&\,\,0 \ , \notag\\
\frac{{\rm d} M_2}{{\rm d}x}=&-\frac{\epsilon}{x}M_2\ , \notag \\
\frac{{\rm d} M_3}{{\rm d}x}=&-\frac{2\epsilon}{x}M_3 \ , \notag \\
\frac{{\rm d} M_4}{{\rm d}x}=&\,\, 0 \ , \notag\\
\frac{{\rm d} M_5}{{\rm d}x}=&\,\frac{1}{x(x-4)}(M_1-2M_5)+\frac{\epsilon}{x(x-4)} ((M_2-2M_5)x-2M_1+4M_5)\ ,\notag\\
\frac{{\rm d} M_6}{{\rm d}x}=&\,\frac{1}{x(x-4)}(M_1-M_2-2M_6) +\frac{\epsilon}{x(x-4)}(-2M_6x-2M_1+4M_6) \ ,\notag\\
\frac{{\rm d} M_7}{{\rm d}x}=&\,\frac{1}{x(x-4)}(M_2-M_3-2M_7) + \frac{\epsilon}{x(x-4)}(-3M_7x-2M_2+8M_7) \ ,\notag\\
\frac{{\rm d} M_8}{{\rm d}x}=&\,\frac{-M_8-2M_9}{2x}+\epsilon \left[\frac{-M_2+M_3-2M_8+2M_9}{2(x-1)}+\frac{M_2-M_3-4M_8-2M_9}{2x}\right]\ ,\notag\\
\frac{{\rm d} M_9}{{\rm d}x}=&\,\epsilon \left[\frac{M_2-M_3+2M_8-2M_9}{2(x-1)}+\frac{-M_2+M_3}{2x}\right] \ ,\notag\\
\frac{{\rm d} M_{10}}{{\rm d}x}=&\,\frac{M_1-2M_5}{2x(x-4)}+\epsilon \left[\frac{-3M_1-8M_{10}+2M_2-8M_4+2M_5}{4(x-4)}\right.\nonumber\\
&\left.+\frac{3M_1-4M_{10}-2M_2+8M_4-2M_5-4M_6}{4x}\right] \ ,\notag\\
\frac{{\rm d} M_{11}}{{\rm d}x}=&\,\frac{-M_1-4M_{11}+2M_5+4M_6-4M_7+8M_9+M_{11}x-M_6x+M_7x -2M_9x}{x(x-4)} \notag \\ 
&+\epsilon \bigg[\frac{M_1-4M_{11}+2M_2-2M_3-2M_5+16M_8+16M_9}{2(x-4)}  \notag\\
&+\frac{-M_1-4M_{11}-2M_2+2M_3+2M_5+4M_6+8M_9}{2x}\bigg] \ ,\notag\\
\frac{{\rm d} M_{12}}{{\rm d}x}=&-\frac{2(2M_{12}-M_6+M_7)}{x(x-4)}+ \epsilon \left[\frac{-2M_{12}-M_6}{x-4}+\frac{-2M_{12}+M_6}{x}\right] \ ,\notag\\
\frac{{\rm d} M_{13}}{{\rm d}x}=&\,\frac{\epsilon}{x(x-2)}(4M_{10}-2M_{11}-4M_{12}+4M_{13}+2M_2-M_3-2M_5+4M_6-4M_7)\notag\\ 
&+\frac{\epsilon}{x-2} (M_{12}-3M_{13}) \ .
\end{align}
In general, the linear dependence of the dimensional parameter $\epsilon$ permits a systematic transformation of the MIs to a canonical basis via the method of Magnus and Dyson series~\cite{Argeri:2014qva}. Here, we use a more practical approach~\cite{Chen:2021gjv}. We solve the above DEs for ${M}_i$s in the four-dimensional space, i.e., $\epsilon=0$, and identify the canonical basis elements as combinations of integration constants. Taking $M_{1,2,3,4,5}$ for example, in the case with $\epsilon=0$ their solutions can be readily obtained, 
\begin{align}
M_1=C_1\ ,\quad M_2=C_2\ ,\quad  M_3=C_3\ ,\quad M_4=C_4\ ,\quad M_5=\frac{C_1}{2}-\frac{C_5}{2}\sqrt{\frac{x}{x-4}}\ ,
\end{align}
where the $C_i$ are integration constants. On the other hand, a canonical basis $F_i$ must be constants, since ${\rm d}F_i/{\rm d}x=0$ when $\epsilon=0$. Therefore, the canonical form can be written down as
\begin{align}
F_1&:=C_1=M_1\ ,\quad F_2:=C_2=M_2\ ,\quad F_3:=C_3=M_3\ ,\quad F_4:=4C_4=4M_4\ , \notag\\
F_5&:=-\frac{C_5}{2}=-\sqrt{\frac{x-4}{4x}}\,(M_1-2M_5)\ .\label{eq.DE.F5tox}
\end{align}
Going back to the case with $\epsilon\neq 0$, the DEs for $F_{1,2,3,4,5}$ take the following form
\begin{align}
\frac{{\rm d}F_{1,4}}{{\rm d}x}=0\ , \frac{{\rm d}F_{2}}{{\rm d}x}=-\frac{\epsilon}{x}F_2\ , \frac{{\rm d}F_{3}}{{\rm d}x}=-\frac{2\epsilon}{x}F_3\ ,
\frac{\mathrm{d}F_5}{\mathrm{d}x}=\epsilon\left[
-\frac{F_1-F_2}{\sqrt{x}\sqrt{x-4}}+\frac{2(2-x)}{x(x-4)}F_5
\right]\ ,
\end{align}
where $\epsilon$ is disentangled from the kinematics as expected~\cite{Henn:2013pwa}. In this way, we obtain the canonical basis $\boldsymbol{F}=\{F_1,F_2,\cdots,F_{13}\}^T$, which are related to $\boldsymbol{M}$ via
\begin{align}
    F_1=& \, M_1\ ,\\
    F_2=& \, M_2\ ,\\
    F_3=& \, M_3\ ,\\
    F_4=& \, 4 M_4\ ,\\
    F_5=&-\sqrt{\frac{x-4}{4x}}(M_1-2M_5)
    \ ,\\
    F_6=&-\sqrt{\frac{x-4}{x}}(M_1-M_2-2M_6)
    \ ,\\
    F_7=&-\sqrt{\frac{x-4}{4x}}(M_2-M_3-2M_7)
    \ ,\\
    F_8=&-2M_9-\sqrt{\frac{x}{4}} (M_8+2M_9)
    \ ,\\
    F_9=&\,\sqrt{x}(M_8+2M_9)
    \ ,\\
    F_{10} =&\,\frac{1}{4}(M_1+4M_{10}-2M_5)\ ,\\
    F_{11} =&-\frac{M_1}{2}+M_5+M_6-M_7+3M_9-\sqrt{x}(M_8+2M_9) \notag \\ 
    &+\frac{1}{x}(2M_1+2M_{11}-2M_2+M_3-2M_5-4M_6+4M_7-4M_9)
    \ ,\\
    F_{12}=&\,\frac{(x-4)}{8x}(M_1+4M_{12}-2M_2+M_3-4M_6+4M_7) 
    \ ,\\
    F_{13} =&\, M_{13}\ .\label{eq.DEs.FtoM}
\end{align}
The relations between the canonical basis and the dot-basis in eq.~\eqref{eq.master.int.Is} are given in appendix~\ref{sec.app.relations}.

To proceed, we perform a rationalization of the square roots appearing in the canonical basis, namely, $\sqrt{x}$ and $\sqrt{x-4}$. With the help of the software package \texttt{RationalizeRoots}~\cite{Besier:2019kco}, we change the integration variable $x$ to $z$ according to\footnote{Inversely, we choose the branches $z=\frac{1}{2}\sqrt{\frac{y-2}{y+2}}=\frac{1}{2}\sqrt{\frac{M-2m}{M+2m}}$ and $y=\sqrt{x}=\frac{M}{m}$.} 
\begin{align}
x=y^2\ ,\quad y=\frac{2(1+4z^2)}{1-4z^2}\ .
\end{align}
For instance, the DE for $F_5$ in eq.~\eqref{eq.DE.F5tox} becomes
\begin{align}
\frac{\mathrm{d}F_5}{\mathrm{d}z}&=\epsilon\left[
\frac{8(F_1-F_2)}{4z^2-1}
+\frac{2(16z^4+24z^2+1)}{z(4z^2-1)(4z^2+1)}F_5
\right]\ ,
\end{align}
where the coefficients of the combinations of various $F_i$ are rational functions of $z$. 

Eventually, the DEs for $\boldsymbol{F}=\{F_1,F_2,\cdots,F_{13}\}^T$ can be compactly cast as
\begin{align}
{\rm d} \boldsymbol{F}(z;\epsilon)= \epsilon (\,{\rm d}\widetilde{A}\,)\, \boldsymbol{F}(z;\epsilon)\ ,\quad {\rm d}\widetilde{A}=\sum_{i=1}^{7}  {A}_i\, {\rm d}\log(l_i)\ ,\label{eq.DEs.good.form}
\end{align}
referred as to the canonical form or the $d\log$ form~\cite{Henn:2013pwa,Henn:2014qga}. Here, $A_i$ ($i=1,\cdots,7$) are rational matrices of dimension $13\times13$. The arguments $l_i$ of the logarithms are known as letters, and the set of all independent letters are called {\it alphabet}. In our present case, the {\it alphabet} consists of the following $7$ letters:
\begin{align}
l_1 &= z\ ,\quad
l_2 = 2z-1\ ,\quad
l_3 = 2z+1\ ,\quad
l_4 = 4z^2+1\ ,\quad \nonumber\\
l_5 &= 4z^2+3\ ,\quad
l_6 = 12z^2+1\ ,\quad
l_7 = 16z^4+24z^2+1\ .
\end{align}
These letters $l_i$ identify the positions of the singularities in the kinematic space. To expose the singularities as simple poles, the differential matrix ${\rm d}\tilde{A}$ can be rewritten as:
\begin{align}
{\rm d}\widetilde{A}=\sum_{i=1}^{13}  {A}_i^\prime\, {\rm d}\log(l_i^\prime)\ ,\quad l^\prime_i = z-z_i^0\ ,
\end{align}
with the rational matrices $A_i^\prime$ and simple poles $z_i^0$ given by
\begin{align}
A^\prime_1&= A_1\ ,\quad z_1^0 = 0\ ,\notag\\
A^\prime_2&= A_2\ ,\quad z_2^0=+\frac{1}{2}\ ,\notag\\
A^\prime_3&= A_3\ ,\quad z_3^0=-\frac{1}{2}\ ,\notag\\
A^\prime_4&= A_4\ ,\quad z_4^0=-\frac{i}{2}\ ,\notag\\
A^\prime_5&= A_4\ ,\quad z_5^0=+\frac{i}{2}\ ,\notag\\
A^\prime_6&= A_5\ ,\quad z_6^0=-\frac{i\sqrt{3}}{2}\ ,\notag\\
A^\prime_7&= A_5\ ,\quad z_7^0=+\frac{i\sqrt{3}}{2}\ ,\notag\\
A^\prime_8&= A_6\ ,\quad z_8^0=-\frac{i}{2\sqrt{3}}\ ,\notag\\
A^\prime_9&= A_6\ ,\quad z_9^0=+\frac{i}{2\sqrt{3}}\ ,\notag\\
A^\prime_{10}&= A_7\ ,\quad z_{10}^0=-\frac{i}{2}\sqrt{3-2\sqrt{2}}\ ,\notag\\
A^\prime_{11}&= A_7\ ,\quad z_{11}^0=+\frac{i}{2}\sqrt{3-2\sqrt{2}}\ ,\notag\\
A^\prime_{12}&= A_7\ ,\quad z_{12}^0=-\frac{i}{2}\sqrt{3+2\sqrt{2}}\ ,\notag\\
A^\prime_{13}&= A_7\ ,\quad z_{13}^0=+\frac{i}{2}\sqrt{3+2\sqrt{2}}\ .\label{eq.poles}
\end{align}
The $7$ original letters $l_i$ are expanded into a total of $13$ linear letters $l'_i$. The set of points $\{z^0_i, i=1,\cdots,13\}$ represents the poles of the master integrals in the complex $z$-plane. This linear form is the most convenient for expressing the solution in terms of GPLs, which are be defined recursively via the iterated integral ($n\ge0$)~\cite{Goncharov:1998kja,Goncharov:2001iea}
\begin{align}
G_{a_1,\cdots,a_n}(z)=G(z^0_{a_1},\cdots ,z^0_{a_n},z)=\int_0^z \frac{{\rm d}t}{t-z^0_{a_1}}G(z^0_{a_2},\cdots ,z^0_{a_n},t)\ ,
\end{align}
with $G(,z)=1$. The values of $z^0_{a_j}$ are specified by the ones in eq.~\eqref{eq.poles}. The number $n$ is referred to as the weight of the GPL. In the special case where all indices are zero, the definition is modified to:
\begin{align}
G_{0,\cdots,0}(z)=G(0, \dots, 0, z) = \frac{1}{n!} \ln^n z \ .
\end{align}
The GPLs satisfy a shuffle algebra, which allows the product of two GPLs of weights $n_1$ and $n_2$ to be expressed as a linear combination of GPLs of weight $n_1+n_2$~\cite{Duhr:2011zq,Goncharov:2005sla}.

\subsection{Analytic solutions\label{sec.sol}}
The canonical DEs in eq.~\eqref{eq.DEs.good.form} can be solved recursively. We expand the canonical basis $\boldsymbol{F}(z; \epsilon)$ as a Taylor series in the dimensional regularization parameter $\epsilon$:
\begin{align}
\boldsymbol{F}(z;\epsilon)=\sum_{k \ge 0}\boldsymbol{F}^{(k)}(z)\epsilon^k\ .
\end{align}
By substituting it into eq.~\eqref{eq.DEs.good.form} and matching the coefficients of the corresponding powers of $\epsilon$, we derive a series of iterative equations in the form:
\begin{align}
    {\rm d} \boldsymbol{F}^{(k)}(z)={\rm d}\widetilde{A}\ \boldsymbol{F}^{(k-1)}(z) \ ,
\end{align}
subject to the initial condition $\boldsymbol{F}^{(-1)}(z)=0$. This recursive structure implies that the coefficients $\boldsymbol{F}^{(k)}(z)$ at each order in $\epsilon$ can be determined via direct integration of the previous order's results weighted by the logarithmic kernels in ${\rm d}\tilde{A}$. Since ${\rm d}\tilde{A}$ consists solely of ${\rm d}\log$ forms with rational arguments, the solution at each order $k$ is naturally expressed as a linear combination of GPLs of weight $k$. In addition, the integral $F_1=M_1=I_{00022}$ is separable and can be directly integrated, leading to 
\begin{align}
F_1=(\epsilon-1)^2(m^2)^{-2\epsilon} \Gamma^2(\epsilon-1)\ .
\end{align}
It is independent of $x$, and thus can be treated as a constant. Therefore, for the sake of simplicity, the $F_i$ functions are normalized to $F_1$,
\begin{align}
  \widetilde{F}_i\equiv F_i/F_1\,~(i=1,\cdots,13)\ .
\end{align}

In this manner, we obtain the solutions for $\widetilde{F}_i$ up to $\mathcal{O}(\epsilon^3)$. The boundary conditions are imposed at $z=1/3$, with their values fixed to high precision by \texttt{AMFlow}~\cite{Liu:2022chg}. At each order of $\epsilon$, the integration constants are expressed in terms of transcendental numbers of the same weight, using the PSLQ algorithm implemented in \texttt{PolyLogTools}~\cite{Duhr:2019tlz}. Below, we present the analytical results for $\widetilde{F}_i$ ($i=1,\cdots,13$), truncated at the order in $\epsilon$ required in our leading two-loop prediction of the sigma term:
\begin{align}
\widetilde{F}_1 =& 1\ ,\\
\widetilde{F}_2 =& 1+2\epsilon\left[G_{2}(z)+G_{3}(z)-G_{4}(z)-G_{5}(z)-\log(2)\right]+2\epsilon^2\left[2G_{2,3}(z) +2G_{3,2}(z)\right. \notag\\  
&\left.-2G_{2,4}(z)-2G_{4,2}(z)-2G_{2,5}(z)-2G_{5,2}(z)+2G_{2,2}(z)-\log(4)G_{2}(z)\right.\notag\\ 
&\left.-2G_{3,4}(z)-2G_{4,3}(z)-2G_{3,5}(z)-2G_{5,3}(z)+2G_{3,3}(z)-\log(4)G_{3}(z)\right.\notag\\  &\left.+2G_{4,5}(z)+2G_{5,4}(z)+2G_{4,4}(z)+\log(4)G_{4}(z)+2G_{5,5}(z)+\log(4)G_{5}(z)\right.\notag\\ 
&\left.+\log^22\right]+\mathcal{O}(\epsilon^3)\ ,\\
\widetilde{F}_3 =& 1+4\epsilon\left[G_{2}(z)+G_{3}(z)-G_{4}(z)-G_{5}(z)-\log(2)\right]+8\epsilon^2\left[2G_{2,3}(z) +2G_{3,2}(z)\right. \notag\\ 
&\left.-2G_{2,4}(z)-2G_{4,2}(z)-2G_{2,5}(z)-2G_{5,2}(z)+2G_{2,2}(z)-\log(4)G_{2}(z)\right.\notag\\
&\left.-2G_{3,4}(z)-2G_{4,3}(z)-2G_{3,5}(z)-2G_{5,3}(z)+2G_{3,3}(z)-\log(4)G_{3}(z)\right.\notag\\
&\left.+2G_{4,5}(z)+2G_{5,4}(z)+2G_{4,4}(z)+\log(4)G_{4}(z)+2G_{5,5}(z)+\log(4)G_{5}(z)\right.\notag\\ &\left.+\log^22\right]+\mathcal{O}(\epsilon^3)\ ,\\
\widetilde{F}_4 =& -\epsilon^2 \frac{\pi^2}{3}+\mathcal{O}(\epsilon^3)\ ,\\
\widetilde{F}_5 =& -4 \epsilon^2 \left[G_{2,3}(z)-G_{3,2}(z)-G_{2,4}(z)-G_{2,5}(z)+G_{2,2}(z)-\log(2) G_{2}(z)+G_{3,4}(z)\right.\notag\\ 
&\left.+G_{3,5}(z)-G_{3,3}(z)+\log(2) G_{3}(z)\right]+\mathcal{O}(\epsilon^3)\ ,\\
\widetilde{F}_6 =& 2 \epsilon \left[G_{2}(z)-G_{3}(z)\right]-4 \epsilon^2 \left[G_{1,2}(z)-G_{1,3}(z)+3 G_{2,3}(z)-3 G_{3,2}(z)-G_{2,4}(z)\right.\notag\\ 
&\left.+G_{4,2}(z)-G_{2,5}(z)+G_{5,2}(z)-G_{2,2}(z)-\log(2) G_{2}(z)+G_{3,4}(z)-G_{4,3}(z)\right.\notag\\
&\left.+G_{3,5}(z)-G_{5,3}(z)+G_{3,3}(z)+\log(2) G_{3}(z)\right]+\mathcal{O}(\epsilon^3)\ ,\\
\widetilde{F}_7 =& \epsilon \left[G_{2}(z)-G_{3}(z)\right]+\epsilon^2 \left[-2 G_{1,2}(z)+2 G_{1,3}(z)-6 G_{2,3}(z)+6 G_{3,2}(z)-4 G_{4,2}(z)\right.\notag\\
&\left.-4 G_{5,2}(z)+6 G_{2,2}(z)+4 G_{4,3}(z)+4 G_{5,3}(z)-6 G_{3,3}(z)\right]+\mathcal{O}(\epsilon^3)\ ,\\
\widetilde{F}_8 =& \frac{1}{2} \epsilon^2 \left[-8 G_{4,2}(z)-8 G_{5,2}(z)+3 G_{6,2}(z)+3 G_{7,2}(z)+5 G_{8,2}(z)+5 G_{9,2}(z)\right.\notag\\ 
&\left.-8 G_{4,3}(z)-8 G_{5,3}(z)+3 G_{6,3}(z)+3 G_{7,3}(z)+5 G_{8,3}(z)+5 G_{9,3}(z)+8 G_{4,5}(z)\right.\notag\\ 
&\left.+8 G_{5,4}(z)-3 G_{6,4}(z)-3 G_{7,4}(z)-5 G_{8,4}(z)-5 G_{9,4}(z)+8 G_{4,4}(z)+8 \log(2) G_{4}(z)\right.\notag\\ 
&\left.-3 G_{6,5}(z)-3 G_{7,5}(z)-5 G_{8,5}(z)-5 G_{9,5}(z)+8 G_{5,5}(z)+8 \log(2) G_{5}(z)\right.\notag\\
&\left.-\log(8)\left( G_{6}(z)+ G_{7}(z)\right)-5 \log(2) \left(G_{8}(z)+G_9(z)\right)+2 c^{(2)}_8\right]+\mathcal{O}(\epsilon^3) \ ,\\
\widetilde{F}_9= &\epsilon^2 \left[G_{6,2}(z)+G_{7,2}(z)-G_{8,2}(z)-G_{9,2}(z)+G_{6,3}(z)+G_{7,3}(z)-G_{8,3}(z)\right.\notag\\  
&\left.-G_{9,3}(z)-G_{6,4}(z)-G_{7,4}(z)+G_{8,4}(z)+G_{9,4}(z)-G_{6,5}(z)-G_{7,5}(z)+G_{8,5}(z)\right.\notag\\ 
&\left.+G_{9,5}(z)-\log(2) \left(G_{6}(z)+ G_{7}(z)-G_{8}(z)-G_{9}(z)\right)+c^{(2)}_9\right]+\mathcal{O}(\epsilon^3)\ ,\\
\widetilde{F}_{10}=&\,\epsilon^2 \left[-2 G_{2,3}(z)-2 G_{3,2}(z)+2 G_{2,2}(z)+2 G_{3,3}(z)+\frac{\pi^2}{12}\right]+\mathcal{O}(\epsilon^3)\ ,\\
\widetilde{F}_{11}=&\,\epsilon^2 \left[2 G_{2,4}(z)+2 G_{2,5}(z)+2 G_{8,2}(z)+2 G_{9,2}(z)-4 G_{2,2}(z)+\log(4) G_{2}(z)+2 G_{3,4}(z)\right.\notag\\ 
&\left.+2 G_{3,5}(z)+2 G_{8,3}(z)+2 G_{9,3}(z)-4 G_{3,3}(z)+\log(4) G_{3}(z)-2 G_{8,4}(z)-2 G_{9,4}(z)\right.\notag\\  
&\left.-2 G_{8,5}(z)-2 G_{9,5}(z)-\log(4)\left( G_{8}(z)+ G_{9}(z)\right)\right]+\mathcal{O}(\epsilon^3)\ ,\\
\widetilde{F}_{12}=&\,\epsilon^2 \left[-G_{2,3}(z)-G_{3,2}(z)+G_{2,2}(z)+G_{3,3}(z)\right]+\mathcal{O}(\epsilon^3)\ ,\\
\widetilde{F}_{13}=\;&\epsilon^3\Big\{c_{13}^{(3)}
+\Bigl(-\tfrac12 c_{8}^{(2)}-\tfrac54 c_{9}^{(2)}
+\tfrac{\pi^2}{6}\Bigr)
\bigl[G_{12}(z)+G_{13}(z)\bigr]
\notag\\[4pt]
&+\Bigl(3c_{8}^{(2)}+\tfrac72 c_{9}^{(2)}\Bigr)
\bigl[G_2(z)+G_3(z)\bigr]+\Bigl(-2c_{8}^{(2)}-c_{9}^{(2)}-\tfrac{\pi^2}{3}\Bigr)
\bigl[G_4(z)+G_5(z)\bigr] \notag\\[6pt]
&+\sum_{a=10}^{13}
\Bigl[
12(G_{a,2,2}(z)+G_{a,3,3}(z))
-4(G_{a,2,3}(z)
+G_{a,2,4}(z)
+G_{a,2,5}(z)+G_{a,3,2}(z)\notag\\
&\qquad+G_{a,3,4}(z)
+G_{a,3,5}(z))
-2\sum_{k=6}^{9}
\bigl(
G_{a,k,2}(z)+G_{a,k,3}(z)-G_{a,k,4}(z)-G_{a,k,5}(z)
\bigr)\Bigr]
\notag\\[6pt]
&-16\bigl[G_{2,3,2}(z)
+3G_{2,3,3}(z)
-2G_{2,3,4}(z)
-2G_{2,3,5}(z)\bigr]
-16\bigl[3G_{3,2,2}(z)
+G_{3,2,3}(z)
\notag\\
&-2G_{3,2,4}(z)
-2G_{3,2,5}(z)\bigr]
-8\bigl[G_{2,4,2}(z)
-G_{2,4,3}(z)
+G_{2,5,2}(z)
-G_{2,5,3}(z)
\notag\\
&-G_{3,4,2}(z)
+G_{3,4,3}(z)
-G_{3,5,2}(z)
+G_{3,5,3}(z)\bigr]
+16\bigl[G_{4,2,3}(z)
+G_{4,3,2}(z)
\notag\\
&+G_{5,2,3}(z)+G_{5,3,2}(z)\bigr]
-8\bigl[
G_{4,2,4}(z)+G_{4,2,5}(z)
+G_{4,3,4}(z)+G_{4,3,5}(z)
\notag\\
&+G_{5,2,4}(z)+G_{5,2,5}(z)+G_{5,3,4}(z)+G_{5,3,5}(z)
\bigr]-4\bigl[G_{10,2}(z)+G_{10,3}(z)+G_{11,2}(z)\notag\\
&+G_{11,3}(z)+G_{12,2}(z)+G_{12,3}(z)
+G_{13,2}(z)+G_{13,3}(z)-8G_{2,3}(z)-8G_{3,2}(z)
\bigr]\log(2) \notag\\
&-8\bigl[G_{4,2}(z)+G_{4,3}(z)
+G_{5,2}(z)+G_{5,3}(z)\bigr]\log(2)
+\bigl[G_{12}(z)+G_{13}(z)\bigr]\log^2 2 \notag\\[6pt]
&-6\bigl[G_{2}(z)+G_{3}(z)\bigr]\log^2 2
+4\bigl[G_{4}(z)+G_{5}(z)\bigr]\log^2 2
+\sum_{a=10}^{13}\sum_{k=6}^{9}
G_{a,k}(z)\log4 \notag\\[6pt]
&+\bigl[G_{10}(z)+G_{11}(z)\bigr]
\Bigl(-\tfrac12c_{8}^{(2)}
-\tfrac54c_{9}^{(2)}+\tfrac{\pi^2}{6}+\log^2 2\Bigr)
\notag\\[6pt]
&+8\sum_{a=2,3}\sum_{k=6}^{9}
\Bigl[
G_{a,k,2}(z)+G_{a,k,3}(z)
-G_{a,k,4}(z)-G_{a,k,5}(z)-G_{a,k}(z)\log(2)
\Bigr]
\notag\\[6pt]
&-4\sum_{a=4,5}\sum_{k=6}^{9}\Bigl[
G_{a,k,2}(z)+G_{a,k,3}(z)
-G_{a,k,4}(z)-G_{a,k,5}(z)
\Bigr]
\notag\\[6pt]
&+\sum_{k=6}^{9}
\bigl[G_{4,k}(z)+G_{5,k}(z)\bigr]\log(16)\Big\}+\mathcal{O}(\epsilon^4)\ ,
\end{align}
with the constants given by
\begin{align}
c_{8}^{(2)}&=\frac{1}{12}\pi^2+2\log^2 2-\frac{9}{24}\log^2 3-\frac{3}{4}\,\mathrm{Li}_2(-1/3)\ ,\\
c_{9}^{(2)}&=-\frac{1}{6}\pi^2-\frac{1}{4}\log^2 3-\frac{1}{2}\,\mathrm{Li}_2(-1/3)\ ,\\
c_{13}^{(3)}&=-\frac12\pi^2\log 2+\log^3 2+6\log 2\cdot\mathrm{Li}_2(-1/2)+12\,\mathrm{Li}_3(-1/2)+\frac{17}{2}\zeta_3\ .
\end{align}
Only $\widetilde{F}_{13}$ needs to be derived up to $\mathcal{O}(\epsilon^3)$, whereas the others are required up to $\mathcal{O}(\epsilon^2)$.

The merit of the above solutions is twofold. On the one hand, the GPLs in the solutions can be efficiently computed using the C++ library \texttt{GiNaC}~\cite{Vollinga:2004sn}, the Mathematica package \texttt{PolyLogTools}~\cite{Duhr:2019tlz} and the Fortran library \texttt{handyG}~\cite{Naterop:2019xaf}.\footnote{A Julia wrapper for \texttt{handyG}~\cite{Naterop:2019xaf}, developed by one of the authors, is publicly available at \url{https://github.com/fkguo/HandyG.jl}.} On the other hand, the GPLs can be further integrated, leading to the following compact analytical expressions:
\begin{align}
\widetilde{F}_1=&\,1\ ,\\
\widetilde{F}_2=&\,1-2\epsilon\log y+2\epsilon^2 \log^2y+\mathcal{O}(\epsilon^3)\ ,\\
\widetilde{F}_3=&\,1-4\epsilon\log y+8\epsilon^2\log^2 y+\mathcal{O}(\epsilon^3)\ ,\\
\widetilde{F}_4=&-\frac{\pi^2}{3}\epsilon^2+\mathcal{O}(\epsilon^3)\ ,\\
\widetilde{F}_5=&-\epsilon^2\left[2\log^2\rho+2\Li_2(-\rho^2)+\frac{\pi^2}{6}\right]+\mathcal{O}(\epsilon^3)\ , \\ 
\widetilde{F}_6=&\,2\epsilon\log\rho+\epsilon^2 \left[2\log^2\rho-4\log\rho\,\log(1-\rho^4)
  -4\Li_2(-\rho^2)-2\Li_2(\rho^2)\right]+\mathcal{O}(\epsilon^3)\ ,\\
\widetilde{F}_7=&\,\epsilon \log\rho+\epsilon^2 \left[3 \log^2\rho -2\log\rho \log(1-\rho^2)-4\log\rho\log(1+\rho^2)-2\mathrm{Li}_{2}(-\rho^2) \right.\notag\\  &\left.-\mathrm{Li}_2(\rho^2)\right]+\mathcal{O}(\epsilon^3)\ ,\\
\widetilde{F}_8=&\,\epsilon^2 \left[\frac{1}{2} \left(\log y(4\log y-3\log(1+y))+5\mathrm{Li}_2(1-y)-3\mathrm{Li}_2(-y)
\right)+\frac{\pi^2}{6}
\right]+\mathcal{O}(\epsilon^3)\ ,\\
\widetilde{F}_9=&-\epsilon^{2}
\left[\log y\,\log(1+y)+\Li_2(1-y)+\Li_2(-y)+\frac{\pi^2}{3}\right]+\mathcal{O}(\epsilon^3)\ ,\\
\widetilde{F}_{10}=&\,\epsilon^2 \left[\log^2\rho+\frac{\pi^2}{12}\right]+\mathcal{O}(\epsilon^3)\ ,\\
\widetilde{F}_{11}=&\,\epsilon^2\left[-\log^2\rho+2\mathrm{Li}_2(1-y)+\frac{\pi^2}{6}\right]+\mathcal{O}(\epsilon^3)\ ,\\
\widetilde{F}_{12}=&\,\epsilon^2 \left[\frac{1}{2}\log^2\rho\right]+\mathcal{O}(\epsilon^3)\ ,\\
\widetilde{F}_{13}=&\,\epsilon^3\bigg[\frac{3}{2}\zeta_3-\pi^2\log 2
   -2\pi\,y\log y
   +\frac{1+\pi^2}{2}y^2
   -\frac{2\pi}{3}y^3
   -\frac{\pi}{12}y^3\log y\notag\\
  &\quad+\frac{5+18\pi^2}{144}y^4
   +\frac{1}{6} y^4\log y
   -\frac{13\pi}{60}y^5
   -\frac{3\pi}{320}y^5\log y
   +\mathcal{O}(y^6)\bigg]+\mathcal{O}(\epsilon^4)\ ,
\end{align}
with the auxiliary variable 
\begin{align}
\rho=\frac{y-\sqrt{y^2-4}}{2}\ .
\end{align}
With the analytical expressions for the MIs, the UV and PCB subtractions can be carried out straightforwardly. Note that, for $\widetilde{F}_{13}$, the full expression for its $\mathcal{O}(\epsilon^3)$ coefficient is very lengthy, so only its expansion in $y$ up to $\mathcal{O}(y^5)$ is shown.

\section{Renormalization\label{sec.renor}}

The unrenormalized expression of pion-nucleon sigma term $\hat{\sigma}_{\pi N}$ is given by eq.~\eqref{eq.unren.sigmaT}. To renormalize $\hat{\sigma}_{\pi N}$, we multiply it by the nucleon wave function renormalization constant $\mathcal{Z}_N$,
\begin{align}
\sigma_{\pi N} &=\mathcal{Z}_N\,\hat{\sigma}_{\pi N} \ .
\end{align}
The wave function renormalization constant $\mathcal{Z}_N$ is defined as the residue of the nucleon propagator, and its expression has already been derived elsewhere~\cite{Liang:2025cjd}. It is usually organized in a chiral series as $\mathcal{Z}_N=1+\delta \mathcal{Z}_N^{(2)}+{\delta\mathcal{Z}_N^{(3)}}+\mathcal{O}(p^4)$. Within our working accuracy, the above equation should be truncated at $\mathcal{O}{(p^5)}$, resulting in
\begin{align}
\sigma_{\pi N} 
&= -4c_1M^2-4e_m M^4+\sigma_\text{1-loop}+\sigma_\text{2-loop}+\sigma_{\rm wf}+\sigma_{\rm os}\ .\label{eq.sigma.full.EOMS}
\end{align}
The wave function renormalization introduces the term $\sigma_{\rm wf}$, responsible for the chiral corrections on the external nucleon legs up to $\mathcal{O}{(p^5)}$. Here, $\sigma_\text{1-loop}$ and $\sigma_\text{2-loop}$ are given by eqs.~\eqref{eq.sigma.1lo} and~\eqref{eq.sigma.2lo}, respectively, but with the physical nucleon mass $m_N$ replaced by $m_4$ in $\sigma_{1a}$ (c.f., eq.~\eqref{eq.sigma.1a}). Such a replacement yields a contribution of $\mathcal{O}(p^5)$, which is denoted by $\sigma_{\rm os}$. Specifically, for the last two terms, one has
\begin{align}
\sigma_{\rm wf} &= \sigma_{\rm wf}^{(4)}+\sigma_{\rm wf}^{(5)}\ ,\quad \sigma_{\rm wf}^{(4)}=(- 4c_1 M^2)\delta \mathcal{Z}_N^{(2)}\ ,\quad   \sigma_{\rm wf}^{(5)}= \left(\sigma_{1a}\big|_{m_N\to m}\right)\delta \mathcal{Z}_N^{(2)}\ ,\notag\\
\sigma_{\rm os} &=\sigma_{1a}^\prime(m_N-m)= \sigma_{1a}^\prime\, m_N^{(1a)}\ ,
\end{align}
with 
\begin{align}
\sigma_{1a}^\prime = \dfrac{\partial \sigma_{1a}}{\partial m_N}\bigg|_{m_N\to m}\ ,\quad   \delta\mathcal{Z}_N^{(2)}=\frac{\partial\Sigma_{1a}(\slashed{p},m)}{\partial\slashed{p}}\bigg|_{\slashed{p}=m}\ ,\quad 
m_N^{(1a)}=\Sigma_{1a}(m,m) \ , 
\end{align}
where $\Sigma_{1a}(\slashed{p},m)$ corresponds to the self-energy contributing from diagram $(1a)$ of figure~\ref{fig.tree.and.1loop}, without insertion of the scalar current.

We are now in the position to address the subtraction of the UV divergences and PCB terms in the loop contributions. Renormalization at two-loop level is considerably more complex than in the one-loop case. For instance, it has been shown in ref.~\cite{Liang:2025cjd} that the two-loop renormalization suffers from additional non-local UV divergences and non-local PCB terms. Therein, the EOMS scheme is employed to tackle this problem, and its feasibility at two-loop level is verified via DCA. Within the EOMS scheme, these non-local terms can be canceled by shifting the LECs in the one-loop contributions. In this work, the analytical expressions for the loop integrals obtained in the preceding section provide us with an alternative approach, instead of DCA, to extract the UV and PCB terms. 

With analytical expressions for loop integrals, the PCB terms appearing in the one- and two-loop contributions are easily identified and are given in appendix~\ref{sec.app.subterms}. In the two-loop subtraction terms, the non-local pieces are accompanied by $\log(y)$ or $\log^2(y)$, known as chiral logarithms that characterize low-energy dynamics of QCD. Such terms have to be canceled by shifting the LECs in the one-loop diagrams. That is, 
\begin{align}
[\sigma_\text{1-loop}]_{X\to \Tilde{X}+\delta_X}=[\sigma_\text{1-loop}]_{X\to \Tilde{X}}+\sigma_\text{sub-diag.}\ ,
\quad 
\sigma_\text{sub-diag.}\equiv [\sigma_\text{1-loop}]_{X\to \delta_{X}}\ ,\label{eq.sub.diagram}
\end{align}
where $X\in\{m,g,c_1,c_2,c_3,\ell_3,\ell_4,d_{16},d_{18}\}$ and the second term is referred to as a sub-diagram contribution. The sub-diagram contribution can be regarded as the one-loop counterterm of two-loop diagrams. Specifically, for one-loop diagrams of $\mathcal{O}(p^3)$ and $\mathcal{O}(p^4)$, the shifts of the relevant LECs read
\begin{align}
\mn&=\Tilde{\mn}
-\frac{3 g^2 \mn^3}{2 F^2 \lamb\,\epsilon}
-\frac{g^2 \mn^3\,(6+\pi^2)}{8 F^2 \lamb}\,\epsilon\ ,\\
g&=\Tilde{g}
-\frac{g(g^2-2)\mn^2}{F^2 \lamb\,\epsilon}
+\frac{g^3 \mn^2}{F^2 \lamb}
-\frac{g(g^2-2)\mn^2\,(6+\pi^2)}{12 F^2 \lamb}\,\epsilon\ ,\\
c_1&=\Tilde{c}_1
+\frac{3 g^2 \mn}{8 F^2 \lamb\,\epsilon}
+\frac{3 g^2 \mn}{8 F^2 \lamb}
+\frac{g^2 \mn\,(30+\pi^2)}{32 F^2 \lamb}\,\epsilon\ ,
\\
c_2&=\Tilde{c}_2
-\frac{(g^2-1)^2 \mn}{2 F^2 \lamb\,\epsilon}
-\frac{(g^4+2)\mn}{2 F^2 \lamb}
-\frac{ \bigl[
54+\pi^2
-2g^2(6+\pi^2)
+g^4(42+\pi^2)
\bigr]\mn}{24 F^2 \lamb}
\,\epsilon\ ,
\\
c_3&=\Tilde{c}_3
-\frac{(1-6g^2+g^4)\mn}{4 F^2 \lamb\,\epsilon}
+\frac{9 g^4 \mn}{4 F^2 \lamb}
-\frac{\bigl[
6+\pi^2
-6g^2(22+\pi^2)
+g^4(\pi^2-30)
\bigr]\mn}{48 F^2 \lamb}
\,\epsilon\ ,
\end{align}
with $\lamb=16\pi^2$. For the LECs in the one-loop diagrams of $\mathcal{O}(p^5)$, $(1c)$, $(1d)$ and $(1e)$ in figure~\ref{fig.tree.and.1loop}, only shifts proportional to UV divergences are made, 
\begin{align}
\ell_3=\Tilde{\ell}_3
+\frac{1}{4\lamb\,\epsilon}
\ , \quad
\ell_4=\Tilde{\ell}_4
-\frac{1}{\lamb\,\epsilon}
\ ,\quad
d_{16}=\Tilde{d}_{16}
+\frac{g(1-g^2)}{4 F^2 \lamb\,\epsilon}
\ ,\quad
d_{18}=\Tilde{d}_{18}\ .
\end{align}

The remaining local UV divergences and local PCB terms are absorbed by the LECs in the tree-level contribution via
\begin{align}\label{eq.LECs.2loop}
Y=\frac{\beta_Y^{(22)}}{\Lambda^2\epsilon^2}
-\frac{\beta_Y^{(21)}}{\Lambda^2\epsilon}-\frac{\beta_Y^{(11)}}{\Lambda\epsilon}+\frac{\delta_Y^{(1)}}{\Lambda}+\frac{\delta_Y^{(2)}}{\Lambda^2}+\overline{Y}\ ,\quad Y\in\{c_1, e_m\}\ .
\end{align}
Here the beta functions $\beta^{(ij)}_Y$ and the finite shifts $\delta_Y^{(i)}$ are responsible for canceling UV divergence and PCB terms, respectively. The upper index $i$ of $\beta^{(ij)}_Y$ and $\delta_Y^{(i)}$ denotes the number of loops, while $j$ specifies the power of UV divergent pole $-1/\epsilon$ in four-dimensional spacetime. Evaluated at $\mu=m$, the resulting beta functions and finite shifts read
\begin{align}
\beta_{c_1}^{(22)}=&\,\frac{3(1+6g^2-9g^4)\mn^3}{16 F^4}\ ,\\
\beta_{c_1}^{(21)}=&\,\frac{(1+34g^2-8g^4)\mn^3}{32 F^4}\ ,\\
\beta_{c_1}^{(11)}=&-\frac{3g^2\mn}{8F^2}
+\frac{9c_1 g^2\mn^2}{2F^2}
+\frac{3g^2\ell_4\mn^3}{4F^4}
+\frac{3g(-2d_{16}+d_{18})\mn^3}{2F^2}\ ,\\
\delta_{c_1}^{(1)}=&\,\frac{3g^2\mn(1+8c_1\mn)}{8F^2}\ ,\\
\delta_{c_1}^{(2)}=&-\frac{\mn^3}{64 F^4}\bigl[7 + 118g^2 - 26g^4 - \pi ^2\left(10+20g^2-46g^4\right)\bigr] \ ,\\
\beta_{e_m}^{(22)}=&-\frac{3(3-26g^2+17g^4)\mn}{32 F^4}\ ,\\
\beta_{e_m}^{(21)}=&-\frac{3(1-42g^2+53g^4)\mn}{64 F^4}\ ,\\
\beta_{e_m}^{(11)}=&\,\frac{3(8c_1-c_2-4c_3)}{8F^2}
+\frac{3c_1 g^2}{F^2}-\frac{36c_1^2 g^2 m}{F^2}
+\frac{3g^2\mn(\ell_4-\ell_3)}{2F^4} \notag \\ &
+\frac{3g\mn(d_{18}-2d_{16})}{F^2}\ ,\\
\delta_{e_m}^{(1)}=&\,\frac{3g\mn(2d_{16}-d_{18})}{F^2}
+\frac{3g^2\mn(\ell_3-\ell_4-40c_1^2 F^2)}{2F^4}\ ,\\
\delta_{e_m}^{(2)}=&-\frac{\mn }{128 F^4 }\bigl[123-78g^2 +\pi ^2\left(30-64g^2-150g^4+96 g^4 \log 2 \right)\notag\\
&+3 g^4 \left(305-48 \zeta (3)\right)\bigr]\ .
\end{align}
where $\zeta$ is Riemann's zeta-function.
After subtraction of the UV divergence and PCB terms, the full expression of the renormalized $\sigma_{\pi N}$ can be written as
\begin{align}
\sigma_{\pi N}=&-\underbrace{4\Tilde{c}_1M^2}_{\mathcal{O}(p^2)}+\underbrace{\bar{\sigma}_{1a}}_{\mathcal{O}(p^3)}-\underbrace{4\Tilde{e}_m M^4+\bar{\sigma}_{1b}+\bar{\sigma}_{1a^\prime}+\bar{\sigma}_{\rm wf}^{(4)}}_{\mathcal{O}(p^4)}\notag\\&
+\underbrace{\bar{\sigma}_{1c}+2\bar{\sigma}_{1d}+\bar{\sigma}_\text{2-loop}+\bar{\sigma}_{\rm wf}^{(5)}+\bar{\sigma}_{\rm os}+\bar{\sigma}_\text{sub-diag.}}_{\mathcal{O}(p^5)}\ ,\label{eq.sigma.term.final}
\end{align}
where ${\sigma}_\text{sub-diag.}$ is specified by eq.~\eqref{eq.sub.diagram}. A bar on a loop contribution indicates that the UV divergences and PCB terms have been subtracted. The nucleon mass appearing in the loop contributions of eq.~\eqref{eq.sigma.term.final} is $\Tilde{m}_4=\Tilde{m}-4\Tilde{c}_1M^2-2\Tilde{e}_m M^4$. 
To replace $\Tilde{m}_4$ by $\Tilde{m}$, one must expand $\sigma_{\pi N}$ around $\Tilde{m}$. 
For the $\mathcal{O}(p^5)$ loops, $\Tilde{m}_4$ can be directly replaced by $\Tilde{m}$, since the resulting difference is of higher order. For the $\mathcal{O}(p^3)$ and $\mathcal{O}(p^4)$ loops, the replacement of $\Tilde{m}_4$ by $\Tilde{m}$ follows via
\begin{align}
\bar{\sigma}_{1a}(\Tilde{m}_4)&=\bar{\sigma}_{1a}(\Tilde{m})+\dot{\bar{\sigma}}_{1a}(\Tilde{m})[-4\Tilde{c}_1M^2]+\frac{1}{2}\ddot{\bar{\sigma}}_{1a}(\Tilde{m})[-4\Tilde{c}_1M^2]^2\ ,\label{eq.1a.dot}\\
\bar{\sigma}_{1a^\prime}(\Tilde{m}_4)&=\bar{\sigma}_{1a^\prime}(\Tilde{m})+\dot{\bar{\sigma}}_{1a^\prime}(\Tilde{m})[-4\Tilde{c}_1M^2]\ ,\label{eq.1ap.dot}\\
\bar{\sigma}_{\rm wf}^{(4)}(\Tilde{m}_4)&=\bar{\sigma}_{\rm wf}^{(4)}(\Tilde{m})+\dot{\bar{\sigma}}_{\rm wf}^{(4)}(\Tilde{m})[-4\Tilde{c}_1M^2]\ ,\label{eq.wf.dot}
\end{align}
truncated at $\mathcal{O}(p^5)$. Note that $\bar{\sigma}_{1b}$ is left untouched, since it is independent of the nucleon mass. Here $\dot{\bar{\sigma}}$ and $\ddot{\bar{\sigma}}$ denote the first and second derivatives of $\bar{\sigma}$ with respect to $\Tilde{m}_4$, taken at $\Tilde{m}_4=\Tilde{m}$. The last terms in eqs.~\eqref{eq.1a.dot}, \eqref{eq.1ap.dot} and~\eqref{eq.wf.dot} all contain $\Tilde{c}_1^2$. They actually start contributing only at $\mathcal{O}(p^6)$, one order higher than that assigned by the naive power counting rule. This can be easily seen from the expanded expression of $\sigma_{\pi N}$ in eq.~\eqref{eq.sigma.expanded} that no $\Tilde{c}_1^2$ pieces appear in the $\mathcal{O}(p^5)$ coefficients $\kappa_5$ and $\kappa_6$. Besides, the $\Tilde{c}_1^2$ terms arise from one-loop diagrams with two mass insertions. They do not serve as sub-diagrams for two-loop renormalization, but rather for three-loop renormalization. For these two reasons, their contributions are omitted in our numerical computation in section~\ref{sec.num}.

In covariant BChPT using the EOMS scheme, unlike in mesonic ChPT, the contribution from a given diagram of $\mathcal{O}(p^n)$ generally corresponds to an infinite series that starts at $\mathcal{O}(p^n)$. Thus, the full expression of eq.~\eqref{eq.sigma.term.final} preserves the original analyticity up to the leading two-loop order, in the sense that all UV and PCB terms are solely absorbed by fine-tuning the LECs, without altering the structure of the amplitude. In practice, one may further perform the chiral expansion of eq.~\eqref{eq.sigma.term.final} and truncate it at $\mathcal{O}(p^5)$, leading to the expanded form 
\begin{align}\label{eq.sigma.expanded}
\sigma_{\pi N} = \kappa_1 M^2 + \kappa_2 M^3 + \kappa_3 M^4 \ln \frac{M}{\mu} + \kappa_4 M^4 + \kappa_5 M^5 \ln \frac{M}{\mu} + \kappa_6 M^5 
\end{align}
with the coefficients
\begin{align}
\kappa_1 &= -4 \Tilde{c}_1 \ ,\\
\kappa_2 &= -\frac{9 {\Tilde{g}}^2 \pi}{4 F^2 \Lambda} \ ,\\
\kappa_3 &= \frac{3(8 \Tilde{c}_1 - \Tilde{c}_2 - 4 \Tilde{c}_3)}{F^2 \Lambda} - \frac{3 \Tilde{g}^2}{F^2 \Lambda \Tilde{m}} \ ,\\
\kappa_4 &= -4 \Tilde{e}_m + \frac{6 \Tilde{c}_1 - 3 \Tilde{c}_3}{F^2 \Lambda} + \frac{9 \Tilde{g}^2}{4 F^2 \Lambda \Tilde{m}} + {\frac{12 \Tilde{c}_1 \Tilde{g}^2}{F^2\Lambda}}\ ,\\
\kappa_5 &= -\frac{45 \Tilde{g}^2 \pi}{8 F^4 \Lambda^2} + \frac{30 \Tilde{g}^4 \pi}{F^4 \Lambda^2} \ ,\\
\kappa_6 &= \frac{109 \Tilde{g}^4 \pi}{4 F^4 \Lambda^2} + \frac{15(-2 \Tilde{d}_{16} + \Tilde{d}_{18}) \Tilde{g} \pi}{F^2 \Lambda}  \notag \\
&\quad 
+ \Tilde{g}^2 \left( \frac{111 \pi}{8 F^4 \Lambda^2} + \frac{15 \left( F^2 + 8(-3\Tilde{\ell}_3 + 2\Tilde{\ell}_4) \Tilde{m}^2 \right) \pi}{32 F^4 \Lambda \Tilde{m}^2} \right)\ .
\end{align}
For physical pion mass, the expanded expression in eq.~\eqref{eq.sigma.expanded} is a good approximation to the full expression in eq.~\eqref{eq.sigma.term.final}. For reliable chiral extrapolations of lattice QCD data at unphysical, large pion masses, however, the full expression is preferable to the expanded one.

\section{Numerical validation and results\label{sec.num}}

The analytic expressions for the two-loop MIs obtained in section~\ref{sec.analytic.MIs} are not only convenient for performing renormalization, as detailed in section~\ref{sec.renor}, but also efficient for numerical computations. In this section, we first validate the analytical expressions for both the MIs and $\sigma_{\pi N}$ numerically, and then show the chiral convergence property of $\sigma_{\pi N}$ as well as the contributions of individual two-loop diagrams.

\begin{figure}[ht]
\centering
\includegraphics[width=1\linewidth]{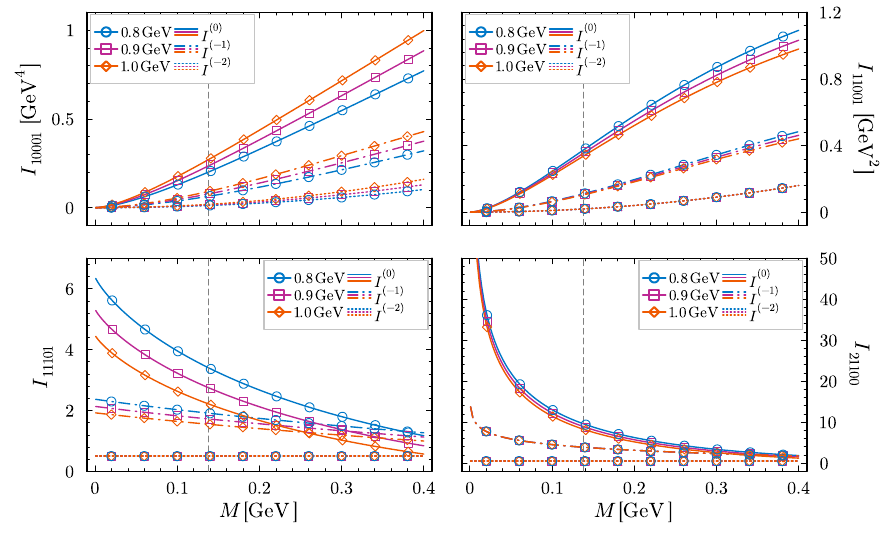}
\caption{Comparison of the numerical results of $I_{10001}$, $I_{11001}$, $I_{11101}$, and $I_{21100}$ obtained from our GPL representation (curves) and from \texttt{AMFlow} (symbols). The solid, dash-dotted and dotted curves represent the finite part $I^{(0)}$, the single-pole residue $I^{(-1)}$ and the double-pole residue $I^{(-2)}$, respectively; see eq.~\eqref{eq.MIs.eps.term} for definitions. Curves with blue circles, magenta squares, and orange diamonds correspond to results evaluated at nucleon masses of $800$, $900$, and $1000$~MeV, respectively.}
\label{fig.numerical.MIs}
\end{figure}

We compute the $13$ MIs in the dot-basis~\eqref{eq.master.int.Is} using \texttt{HandyG}~\cite{Naterop:2019xaf} and compare them with results obtained using the Mathematica package~\texttt{AMFlow}~\cite{Liu:2022chg}. Figure~\ref{fig.numerical.MIs} shows the comparison for $4$ representative MIs, $I_{10001}$, $I_{11001}$, $I_{11101}$, and $I_{21100}$, as functions of the pion mass for $m=800$, $900$, and $1000$~MeV. The MIs are expanded in $\epsilon$ round zero, i.e., around the four-dimensional spacetime, and truncated at $\mathcal{O}(\epsilon^0)$,
\begin{align}
I=\frac{I^{(-2)}}{\epsilon^2}+\frac{I^{(-1)}}{\epsilon}+I^{(0)}+\mathcal{O}(\epsilon)\ ,\label{eq.MIs.eps.term}
\end{align}
where $I^{(-2)}$ and $I^{(-1)}$ are the residues of the double pole and single pole, respectively, and $I^{(0)}$ is the finite part. For brevity, the subscripts $\nu_i$ of the MIs are suppressed. As expected, our results coincide exactly with the \texttt{AMFlow} points throughout the displayed pion mass range of $[0,400]$~MeV. The same exact agreement is found for the remaining nine MIs.

\begin{table*}[t]
\centering
\caption{Computational efficiency of the GPL representation and the \texttt{AMFlow} approaches. In the table, $n$ denotes the call index: $n=1$ refers to the first call, while $n=3$ and $n=50$ correspond to the medians over three and fifty repeated calls, respectively.}
  \label{tab:time-hardware-comparison-simplified}
  \renewcommand{\arraystretch}{1.18}
  \footnotesize
  \setlength{\tabcolsep}{3pt}
  \begin{tabular}{p{3.0cm} p{2.2cm} p{4.2cm} p{1.7cm} p{2.7cm}}
    \toprule
    Approach & Precision & Execution platform &
    First call (s)& Repeated call (s)\\
    \midrule
    {\raggedright\textbf{AMFlow 1.2}\newline Mathematica 12.2.0\par} &
    {\raggedright 14-digit target\par} &
    {\raggedright Apple M1, 16 GB RAM\newline 1 worker; x86-64 via Rosetta\par} &
    286.688 & {140.157 \newline ($n=3$)} \\
    \addlinespace[2pt]
    {\raggedright\textbf{GPL}\newline Julia 1.10.7; \newline HandyG.jl 0.1.0\par} &
    {\raggedright Float64 / ComplexF64\par ($\sim$16 digits)} &
    {\raggedright Apple M1, 16 GB RAM\newline 1 thread; native ARM64\par} &
    8.23135 & {\textbf{0.00766065} \newline ($n=50$)} \\
    \midrule
    \multicolumn{3}{l}{\textbf{AMFlow / GPL time ratio}} &
    34.8 & $1.83\times10^{4}$ \\
    \bottomrule
  \end{tabular}
\end{table*}

The numerical computation using our GPL representation of MIs is more efficient than using \texttt{AMFlow}. The computational efficiency of the two approaches is summarized in table~\ref{tab:time-hardware-comparison-simplified}, where the $13$ MIs in the dot-basis~\eqref{eq.master.int.Is} are evaluated at $M=139$~MeV and $m=939$~MeV. For the first call, our GPL approach takes $8.23135$s, compared with $286.688$s for \texttt{AMFlow}.\footnote{The first call includes the symbolic preparation in \texttt{AMFlow} and the just-in-time compilation in Julia. Repeated \texttt{AMFlow} calls reuse the symbolic data and perform fresh numerical solves, whereas the GPL cache is cleared before each timed batch.} After the initial preparation, the median time per evaluation is $0.00766065\mathrm{s}$ for the GPL implementation (median over $n=50$ calls) and $140.157\mathrm{s}$ for \texttt{AMFlow} (median over $n=3$ calls). The corresponding time ratios are $34.8$ and $1.83\times10^4$, respectively. In other words, the GPL implementation is about $35$ times faster for the first evaluation and about four orders of magnitude faster for repeated evaluations. The short evaluation time after initialization is particularly useful for calculations requiring repeated calls at different pion masses.

\begin{table}[tb]
\centering
\caption{Values of the LECs used in the numerical computation of $\sigma_{\pi N}$. The values are quoted at the renormalization scale $\mu=m_N$, with $m_N$ the physical nucleon mass. \label{tab:LECs}}
\renewcommand{\arraystretch}{1.2}
\setlength{\tabcolsep}{7pt}
\begin{tabular}{lr  | lr}
\hline
{\hfill LEC\hfill} & {\hfill Value\hfill}  & {\hfill LEC\hfill} &{\hfill Value\hfill} \\
\hline
$\Tilde m~$ [MeV] & $872.9\pm2.0$~\cite{Liang:2025adz} & $\Tilde{d}_{18}$ [GeV$^{-2}$] & $-0.56\pm1.42$~\cite{Chen:2012nx} \\
$\Tilde{e}_m$ [GeV$^{-3}$] & $-7.58\pm0.16$~\cite{Liang:2025adz} & $F~~$ [MeV] & $86.7$~\cite{FlavourLatticeAveragingGroupFLAG:2021npn} \\
$\Tilde{c}_1~$ [GeV$^{-1}$] & $-1.09\pm0.02$~\cite{Liang:2025adz} & $\Tilde{g}$ & $1.13$~\cite{Yao:2017fym} \\
$\Tilde{c}_2~$ [GeV$^{-1}$] & $3.35\pm0.03$~\cite{Siemens:2016jwj} & $10^3\Tilde{\ell}_3$ & $1.21\pm1.01$~\cite{Gasser:1983yg} \\
$\Tilde{c}_3~$ [GeV$^{-1}$] & $-5.70\pm0.06$~\cite{Siemens:2016jwj} & $10^3\Tilde{\ell}_4$ & $1.17\pm2.85$~\cite{Gasser:1983yg}  \\
$\Tilde{d}_{16}~$[GeV$^{-2}$] & $-0.83\pm0.03$~\cite{Yao:2017fym} & & \\
\hline
\end{tabular}
\end{table}

\begin{figure}[ht]
\centering
\includegraphics[width=1\linewidth]{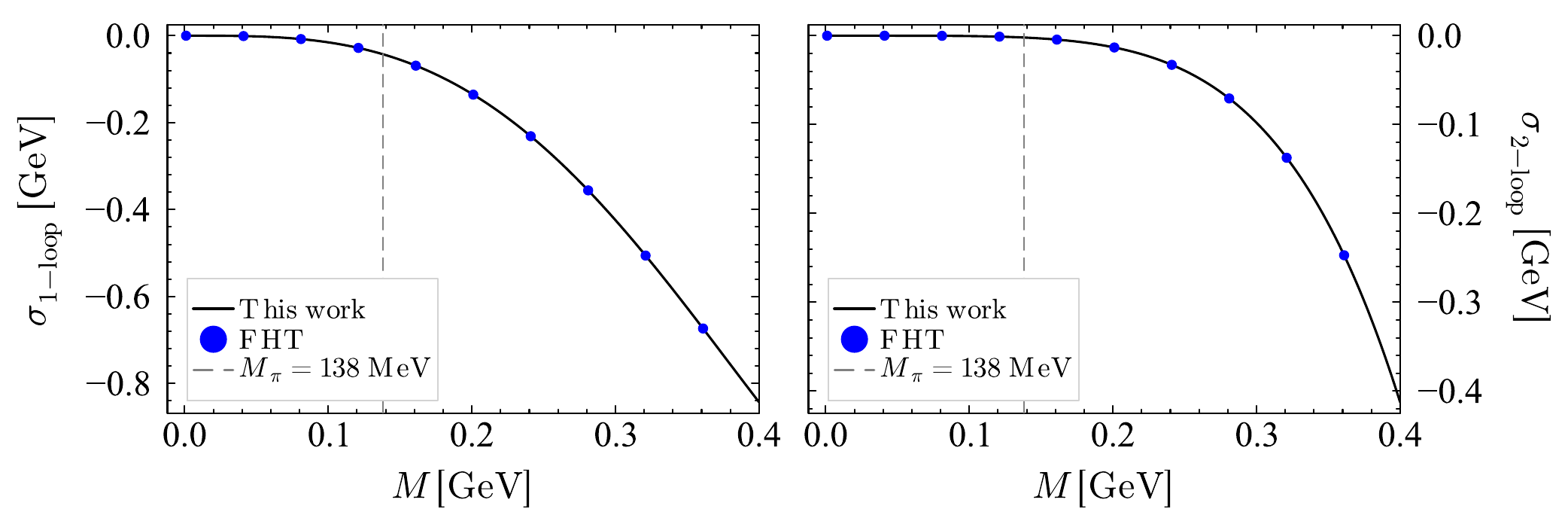}
\caption{Comparison of the one-loop (left) and two-loop (right) contributions to $\sigma_{\pi N}$ with the FHT calculation of ref.~\cite{Liang:2025adz}. Our results are shown as the solid black curves and the FHT results as the blue dots.}
\label{fig.1lo.2lo}
\end{figure}

We now proceed with the numerical check of $\sigma_{\pi N}$. As already mentioned in the Introduction, the $\sigma_{\pi N}$ can be  determined from the nucleon mass using FHT, as done in ref.~\cite{Liang:2025adz}. For clarity, the calculation of $\sigma_{\pi N}$ performed here (from the scalar form factor) and that of ref.~\cite{Liang:2025adz} (from the nucleon mass) are referred to as the direct and FHT approaches, respectively. Figure~\ref{fig.1lo.2lo} shows our numerical results for $\sigma_\text{1-loop}$ (eq.~\eqref{eq.sigma.1lo}) and $\sigma_\text{2-loop}$ (eq.~\eqref{eq.sigma.2lo}), together with those via FHT approaches. The LEC values are chosen to be the same as those in ref.~\cite{Liang:2025adz} and are listed in table~\ref{tab:LECs} for completeness. Our results are represented by the solid black curves, while the FHT ones are shown as blue dots. Their exact agreement verifies the direct calculation presented here. We have checked that all the FHT results for $\sigma_{\pi N}$ in ref.~\cite{Liang:2025adz} can be reproduced through the direct approach.

\begin{figure}[ht]
    \centering
    \includegraphics[width=0.75\linewidth]{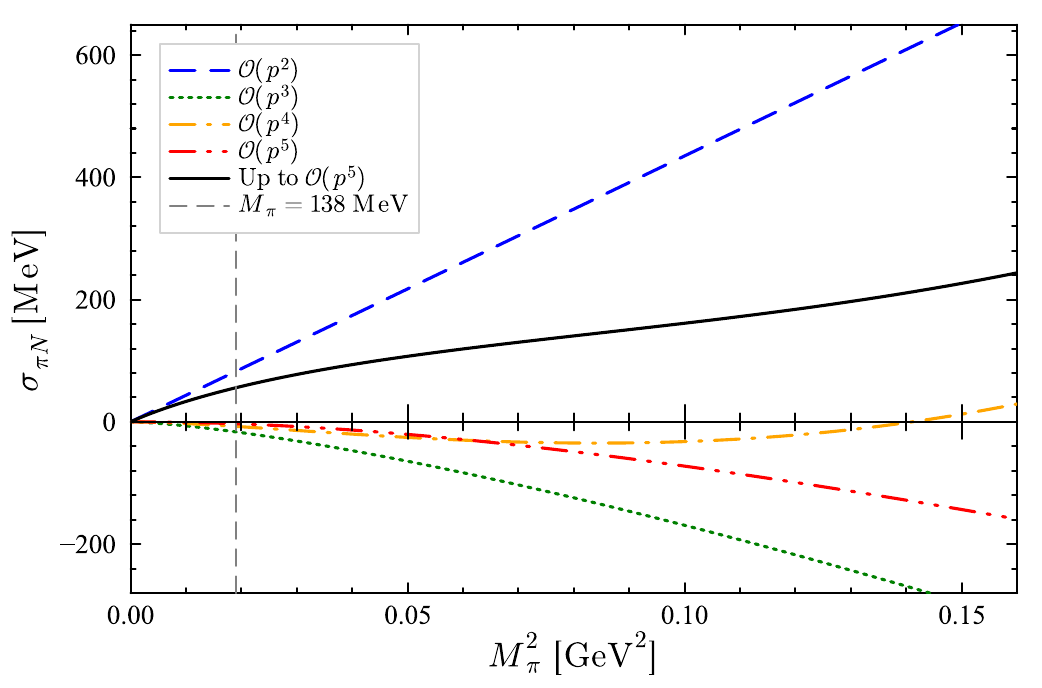}
    \caption{Convergence of the chiral series of $\sigma_{\pi N}$ versus the pion mass $M_\pi$. The blue dashed, green dotted, yellow dash-dotted and red dash-dot-dotted curves give the $\mathcal{O}(p^2)$–$\mathcal{O}(p^5)$ contributions, respectively, and the solid black curve is their sum.}
    \label{fig:sigma-chiral-orders}
\end{figure}

We further examine the convergence of the leading two-loop result for $\sigma_{\pi N}$ obtained in the full EOMS scheme, i.e., eq.~\eqref{eq.sigma.term.final}. The contributions of the individual chiral orders are displayed separately in figure~\ref{fig:sigma-chiral-orders}. Note that here the LO pion mass $M^2$ has been changed to the $\mathcal{O}(p^4)$ pion mass $M_\pi^2$; see refs.~\cite{Bernard:2025gto,Liang:2025adz}. For $M_\pi \lesssim 210$~MeV the chiral series converges reasonably well, the higher-order corrections decreasing steadily in magnitude. Taking the physical point ($M_\pi = 138$~MeV) for example, one finds
\begin{align}
   \sigma_{\pi N} = \underbrace{(+82.88)}_{\mathcal{O}(p^2)}+\underbrace{(-16.41)}_{\mathcal{O}(p^3)}+\underbrace{(-7.44)}_{\mathcal{O}(p^4)}+\underbrace{(-3.07)}_{\mathcal{O}(p^5)}=55.96~\mathrm{MeV}\ ,
   \label{eq.sigma.physical}
\end{align}
where the $\mathcal{O}(p^3)$, $\mathcal{O}(p^4)$ and $\mathcal{O}(p^5)$ terms are suppressed by factors of about $5$, $2.2$ and $2.4$ with respect to the preceding order.\footnote{The central values of the LECs in table~\ref{tab:LECs} are used throughout; for an error budget, see the discussion in ref.~\cite{Liang:2025adz}.}
However, as $M_\pi$ increases beyond $210$~MeV, the $\mathcal{O}(p^5)$ correction becomes comparable to the $\mathcal{O}(p^4)$ one and eventually, around $M_\pi \simeq 250$~MeV, exceeds it, so that the series can no longer be expected to converge. In this regard, the $\mathcal{O}(p^5)$ contribution is important for extrapolating lattice QCD data obtained at $M_\pi>210$~MeV down to the physical point.

\begin{figure}[ht]
    \centering
    \includegraphics[width=0.75\linewidth]{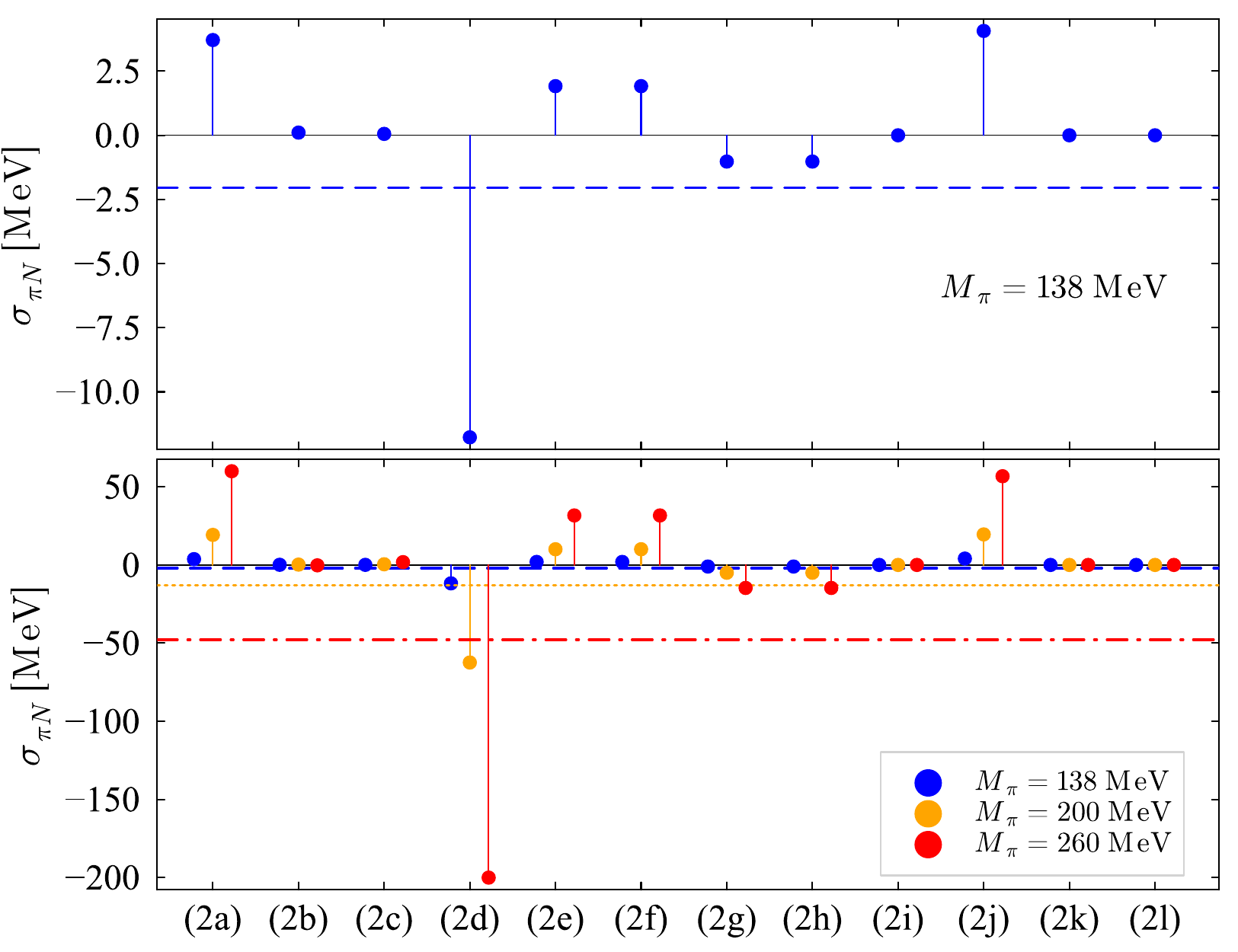}
    \caption{Contributions of the individual two-loop diagrams to $\sigma_{\pi N}$ at $M_\pi= 138,200,260$~MeV, after PCB subtraction. Diagrams $(2i)$, $(2k)$, and $(2l)$ are identically zero, while $(2e)$ and $(2f)$ are equal, as are $(2g)$ and $(2h)$.}
    \label{fig:sigma-two-loop-diagrams}
\end{figure}

The two-loop diagrams of figure~\ref{fig.2loop} dominate the $\mathcal{O}(p^5)$ contribution, and their individual sizes at three representative pion masses, $M_\pi = 138$, $200$ and $260$~MeV, are shown in figure~\ref{fig:sigma-two-loop-diagrams}. At all three masses, diagram $(2d)$ gives the most negative contribution, while $(2a)$ and $(2j)$ provide the dominant positive ones. At the physical pion mass, diagram $(2j)$ alone contributes $+4.07$~MeV to $\sigma_{\pi N}$, the largest positive value, highlighting the importance of isoscalar $\pi\pi$ rescattering, a mechanism that first appears at the two-loop level.

It is also interesting to compare this result with the values obtained
using a Roy-Steiner (RS) equation analysis of pion-nucleon scattering, 
see e.g. \cite{Hoferichter:2015dsa,Hoferichter:2015hva,Hoferichter:2023ptl}.
The most recent value is $\sigma_{\pi N} = 59.0(3.5)\,$MeV, which agrees with the value given in Eq.~\eqref{eq.sigma.physical} within uncertainties. This means that the long-standing  tension between various lattice QCD
and RS results, see e.g.~\cite{Hoferichter:2016ocj}, seems to fade away.

\section{Summary and outlook\label{sec.summary}}

We calculate the $\sigma_{\pi N}$ from the forward isoscalar-scalar nucleon matrix element within covariant BChPT up to $\mathcal{O}(p^5)$, i.e., the leading two-loop order. After IBP reduction, the two-loop integrals are reduced to a set of $13$ master integrals. Solving their DEs in a canonical basis yields analytic expressions in terms of GPLs. These analytic expressions permit a much faster numerical evaluation than the \texttt{AMFlow} package. In addition, they make the UV divergences and the PCB terms explicit, facilitating a straightforward generalization of the EOMS scheme from one-loop to two-loop level. We have checked that the $\sigma_{\pi N}$ derived here is identical to that obtained from the two-loop nucleon mass through the FHT in ref.~\cite{Liang:2025adz}.

Our analytic two-loop expression of  $\sigma_{\pi N}$ maintains the correct power counting and preserves the original analyticity of the loop functions. It also incorporates the isoscalar $\pi\pi$ rescattering effect, which first emerges at two-loop order. Hence, it is well suited for the chiral extrapolation of modern lattice QCD data, aiming at a reliable extraction of the value of the $\sigma_{\pi N}$. Moreover, beyond the sigma term at zero momentum transfer, the present framework can also be extended to the nucleon scalar form factor at finite momentum transfer, providing access, e.g., to the scalar radius of the nucleon. Such work is underway.

\acknowledgments 
We would like to thank Profs. Long-Bin~Chen, Jian~Wang, Xing~Wang, Zhiguang~Xiao and Han-Qing~Zheng for helpful discussions. This work is supported by the National Nature Science Foundations of China under Grants No.~12275076, No.~12335002, No.~12547166, No.~12605144, No.~12675100, No.~12125507, and No.~12447101; by the Science Fund for Distinguished Young Scholars of Hunan Province under Grant No.~2024JJ2007; by the Fundamental Research Funds for the Central Universities under Grant No.~531118010379; by Science Research Project of Hebei Education Department under Grant No. QN2025063; by the Science Foundation of Hebei Normal University under Grants No. L2025B09; by Hebei Natural Science Foundation under Grant No. A2025205018; by Hunan Province Major Basic Research Projects under Grant No. 2026JC0006; by the Chinese Academy of Sciences (CAS) under Grant No. YSBR-101; by the CAS President's International Fellowship Initiative (PIFI) (Grant No.~2025PD0022); by ERC AdG EXOTIC (grant No. 101018170); and
by Deutsche For\-schungsgemeinschaft (DFG) under Grant No. 525056915
under Germany's Excellence Strategy -- EXC 3107 -- Project-ID~533766364.

\appendix
\section{Definition of the loop integrals\label{sec.app.ints}}

In dimensional regularization, the one-loop integrals are defined by
\begin{align}
J_{\nu_1\nu_2}=
\int \frac{{\rm d}^d \ell}{{\rm i}\pi^{d/2}} \frac{1}{[\ell^2-M^2+i0^+]^{\nu_1}[(\ell+p)^2-m^2+i0^+]^{\nu_2}}\ ,\  (p^2=m_N^2)\ ,
\label{eq.1lo.ints}
\end{align}
where $d$ is the dimension of spacetime and $0^+$ denote a positive infinitesimal number. These one-loop integrals can be reduced to three master integrals, $J_{10}$, $J_{01}$ and $J_{11}$. Their analytic expressions can be derived and are given by
\begin{align}
J_{10}&=-\bigl(m^{2} y^{2}\bigr)^{1-\epsilon}\Gamma(-1+\epsilon)\ ,\\
J_{01}&=-\bigl(m^{2}\bigr)^{1-\epsilon}\Gamma(-1+\epsilon)\ ,\\
J_{11}&=\frac{1}{\epsilon} -B_{\rm fin.} + \epsilon B_\epsilon + O(\epsilon^{2})\ ,
\end{align}
where $\epsilon=(4-d)/2$ and the coefficients are
\begin{align}
   B_{\rm fin.} &= -\big[2-\gamma_{E} - y \log(\rho(y)) \sigma(y) - \log(y) (y^{2} + 2)- 2 \log(m) + \log(y^{2}) \big] \ ,\\
   B_{\epsilon} &= 3+\frac{\pi^{2}}{12} +\frac{\gamma_{E}}{2}(\gamma_{E} - 2)- y \sigma(y) \bigl(\log(\rho(y)) (-2 \log(1 - \rho(y)^{2})  \notag\\
&\quad - 4 \log(\rho(y)^{2} + 1) + 3 \log(\rho(y)))  - 2 \operatorname{Li}_{2}(-\rho(y)^{2}) - \operatorname{Li}_{2}(\rho(y)^{2})\bigr) \notag\\
&\quad + (1 - \gamma_{E}) (-4 \log(m) + \log(m^{2} y^{2}) + 1) + \log(y)^{2} (3 y^{2} + 2) \notag\\
&\quad + (\gamma_{E} + 4 \log(m) - \log(m^{2} y^{2}) - 2) \bigl(y \log(\rho(y)) \sigma(y)  + \log(y) (y^{2} + 2)\bigr)\notag \\
&\quad + 4 \log(m) (2 \log(m) - 1)  + \log(m^{2} y^{2}) (-3 \log(m) + \log(y) + 1) \ .
\end{align}
Here, $\gamma_E$ is the Euler constant, $\sigma(y)=\sqrt{y^2-4}$ and $\rho(y)=[y-\sigma(y)]/{2}$. With the analytic one-loop MIs, one can readily obtain the analytic expressions for the one-loop contributions. For example, in  eqs.~\eqref{eq.1a.dot}, \eqref{eq.1ap.dot} and~\eqref{eq.wf.dot}, 
\begin{align}
    \sigma_{1a}(m)=&\,\frac{3g^2m^3y^2}{2F^2\lambda}
\left[\frac{1}{\epsilon}+
1-2\log(\frac{m}{\mu})-2y^2\log y
-\frac{2y(y^2-3)\log (\rho(y))}{\sigma(y)}
\right]\ ,\\
\sigma_{1a^\prime}(m)=&\,\frac{6c_1g^2m^4y^2}{F^2\lambda}
\left[-\frac{6+y^2}{2\epsilon}+
2-y^2+(y^2+6)\log(\frac{m}{\mu})+y^2(y^2-3)\log y
\right. \notag \\ & \left.+\frac{y^3(y^2-6)\log(\rho(y))}{\sigma(y)}
\right]\ ,\\
\sigma_{\rm wf}^{(4)}(m)=&\,\frac{6c_1g^2m^4y^4}{F^2\lambda}
\left[2-\frac{1}{2\epsilon}+\log(\frac{m}{\mu})+(3-2y^2)\log y
-\frac{2y(y^2-3)\log (\rho(y))}{\sigma(y)}
\right].
\end{align}

For two-loop integrals, there are only $5$ independent irreducible scalar products that can be constructed from $\ell_1$, $\ell_2$ and $p$. Therefore, a convenient definition of two-loop integrals is given by
\begin{align}
I_{\nu_1\nu_2\nu_3\nu_4\nu_5}=
\int \frac{{\rm d}^d \ell_1}{{\rm i}\pi^{d/2}}\frac{{\rm d}^d \ell_2}{{\rm i}\pi^{d/2}} \frac{1}{\mathcal{D}_1^{\nu_1}\mathcal{D}_2^{\nu_2}\mathcal{D}_3^{\nu_3}\mathcal{D}_4^{\nu_4}\mathcal{D}_5^{\nu_5}}\ ,\  (p^2=m_N^2)\ ,\label{eq.def.tlo.int}
\end{align}
where the denominators are defined by
\begin{align}
&\mathcal{D}_1=\ell_1^2-M^2+i0^+ \ , \quad
\mathcal{D}_2=\ell_2^2-M^2+i0^+ \ , \quad \notag \\
&\mathcal{D}_3=(\ell_1+\ell_2+p)^2-m^2+i0^+ \ , \notag \\
&\mathcal{D}_4=(\ell_1+p)^2-m^2+i0^+     \ , \quad
\mathcal{D}_5=(\ell_2+p)^2-m^2+i0^+ \ .
\end{align}
It is worthy noting that, with the above definitions, one has to multiply each loop by a prefactor 
\begin{align}
 \kappa = \frac{i}{16\pi^2}(4\pi\mu^2)^\epsilon  \ . \label{eq.kappa}
\end{align}
Furthermore, the $\widetilde{\text{MS}}=\overline{\text{MS}}-1$ subtraction scheme is commonly used in ChPT, which is realized by performing the following scale substitution 
\begin{align}
    \mu^2 \to \frac{\mu^2}{4\pi} e^{(\gamma_E - 1)} \ .
\end{align}

\section{Relations between the dot-basis and the canonical basis}
\label{sec.app.relations}
By applying the relations between $F$ and $M$ given in eqs.~\eqref{eq.DEs.FtoM}, we obtain the explicit analytical expressions for the $13$ master integrals. Subsequently, the $13$ master integrals $M$ can be reduced to a simpler set of basis master integrals via IBP reduction. The relations between the basis master integrals and $F$ are given below:
\begin{align}
    I_{00101}=&\,\frac{\mn^4}{(\epsilon-1)^2}F_1\ ,\\
    I_{11000}=&\,\frac{M^4}{(\epsilon-1)^2}F_3\ ,\\
    I_{10001}=&\,\frac{M^2\mn^2}{(\epsilon-1)^2}F_2\ ,\\
    I_{00111}=&\,\frac{(11 \epsilon \mn^2 -3 \mn^2)F_1+8\epsilon \mn^2F_4}{(2\epsilon-1)(3\epsilon-2)(3\epsilon-1)}\ ,\\
    I_{01101}=&-\frac{(M^2-2\mn^2)F_1 - M^2F_2 + \sqrt{M^2-4 \mn^2}\ MF_6}{2(\epsilon-1)(2\epsilon-1)}\ ,\\
    I_{10101}=&-\frac{(M^2-2 \mn^2) F_1 - 2 M^2 F_2 + 2 \sqrt{M^2-4 \mn^2}\ M F_5 }{2(\epsilon-1)(2\epsilon-1)}\ ,\\
    I_{11001}=&-\frac{(M^4-2\mn^2M^2)F_2-M^4F_3+2\sqrt{M^2-4\mn^2}\ M^3 F_7}{2(\epsilon-1)(2\epsilon-1)\mn^2}\ ,\\
    I_{11100}=&\,\frac{1}{(2\epsilon-1)(9\epsilon^2-9\epsilon+2)\mn^2}\Big[\big((8\epsilon-2)M^4+(4-8\epsilon)\mn^2M^2+(8\epsilon-2)\mn^4\big)F_8 \notag \\ 
    &+\big((4\epsilon-1)M^4+8\epsilon \mn M^3+(2-4\epsilon)\mn^2M^2+8\epsilon \mn^3 M+(4\epsilon-1)\mn^4\big)F_9 \notag \\  &+\big(2\epsilon \mn^2 M^2+(8\epsilon-2)\mn^4\big)F_2+\big((5\epsilon-2)\mn^2 M^2+(1-4\epsilon)\mn^4\big)F_3\Big]\ ,\\
    I_{11101}=&-\frac{1}{8 (2 \epsilon-1)^2 (3 \epsilon-1) \mn^4}\Big[(2-6\epsilon)(M^2-2 \mn^2)^2 F_1+(12\epsilon-4)(M^4-4 \mn^2 M^2) F_{11} \notag \\ &+
    4 \left(3 (1-3 \epsilon) M^2 \mn^2+(3 \epsilon-1) M^4+2 (4 \epsilon-1) \mn^4\right)F_2+\left(4(1-4\epsilon)\mn^4
    \right. \notag  \\ 
    & \left.+(2-6\epsilon)(M^4-2 \mn^2 M^2) \right)F_3+\left[(18\epsilon-6) M^4 +(-16\epsilon+8) \mn^2 M^2\right. \notag \\ 
    &\left.+(32\epsilon-8) \mn^4 \right]F_8
    +\left[(21\epsilon-7) M^4 +(-56\epsilon+20) \mn^2 M^2 +32\epsilon \mn^3 M \right. \notag \\ 
    &\left.+(16\epsilon-4) \mn^4 \right]F_9
    +(4-12\epsilon)(M^3-2 \mn^2 M)\sqrt{M^2-4 \mn^2}\ F_5+(2-6\epsilon) \notag \\ 
    &(M^3-2 \mn^2 M)\sqrt{M^2-4 \mn^2}\ F_6+(12\epsilon-4) M^3 \sqrt{M^2-4\mn^2}\ F_7\Big]\ ,\\
    I_{21100}=&\,\frac{1}{2(2\epsilon-1)(3\epsilon-1)\mn^2}\Big[\big((2-8\epsilon)M^2+(4\epsilon-2)\mn^2\big)F_8-2\epsilon \mn^2 F_2
    \notag \\ 
    &+(1-2\epsilon)\mn^2 F_3+\big((1-4\epsilon)M^2-8\epsilon \mn M+(2\epsilon-1)\mn^2\big)F_9\Big]\ ,\\
    I_{10111}=&\,\frac{1}{2(2\epsilon-1)^2(3\epsilon-1)\mn^2}\Big[\big((1-3\epsilon)M^2+(2\epsilon-1)\mn^2\big)F_1+\big((3\epsilon-1)M^2\big)F_2
    \notag \\  
    &+\big((2-6\epsilon)M^2+(24\epsilon-8)\mn^2\big)F_{10}+\big((1-3\epsilon)M\sqrt{M^2-4\mn^2}\big)F_5
    \notag \\  
    &+\big((1-3\epsilon)M\sqrt{M^2-4\mn^2}\big)F_6-4\epsilon \mn^2 F_4\Big]\ ,\\
    I_{11011}=&\,\frac{1}{4(2\epsilon-1)^2 \mn^4}\Big[\big(M^4-4\mn^2M^2+4\mn^4\big)F_1+\big(-2M^4+4\mn^2M^2\big)F_2+M^4F_3
    \notag \\  &+\big(8M^4-32\mn^2M^2\big)F_{12}+\big(2M^3\sqrt{M^2-4\mn^2}-4\mn^2 M\sqrt{M^2-4\mn^2}\big)F_6
    \notag \\ 
    &-4M^3\sqrt{M^2-4\mn^2}\ F_7\Big]\ ,\\
    I_{11111}=&-\frac{1}{\epsilon(2\epsilon-1)\mn^2}F_{13}\ .
\end{align}

\section{Finite subtraction terms of loop contributions\label{sec.app.subterms}}

In this appendix, we explicitly show the PCB term diagram by diagram. For the one-loop diagrams, one has
\begin{align}
\sigma^{\rm PCB}_{1a}&=\frac{3 g^2 m^3 y^2}{32 \pi ^2 F^2} \ , \\
\sigma^{\rm PCB}_{1a'}&=\frac{3 c_1 g^2 m^4 y^2}{4 \pi^2 F^2} \ , \\
\sigma^{\rm PCB}_{1b}&=0 \ , \\
\sigma^{\rm PCB}_{1c}&=\frac{3 g^2 m^5 y^4 (\ell_3-\ell_4)}{8 \pi ^2 F^4} \ , \\
\sigma^{\rm PCB}_{1d}&=\sigma^{\rm PCB}_{1e}=\frac{3 g m^5 y^4 (2d_{16}-d_{18})}{8 \pi ^2 F^2}  \ . 
\end{align}
For the two-loop diagrams, we have
\begin{align}
\sigma^{\rm PCB}_{2a}=& -
\frac{g^2 m^5 y^2}{512 F^4 \pi^4} 
\left[
18+ \pi^2
+ 3 \pi y\left(-1+\log(64)+6\log(y)
\right)
+y^2\left(3+\pi^2\right.\right.  \nonumber \\ & \left.\left.+18\log(y)+12\log^2(y)
\right)
\right] \ , \\
\sigma^{\rm PCB}_{2b}=&\,\frac{g^4 m^5 y^2}{32768 F^4 \pi^4} 
\left[2038 - 164\pi^2 + 384 \pi y (1+\log(8)+3\log(y)) - y^2 ( 2835  \right. \notag \\  & \left. -190\pi^2+ 384 \pi^2 \log(2) - 576\zeta(3) - 2064 \log(y) - 912 \log^2(y))\right]\ , \\
\sigma_{2c}^{\rm PCB} =& 
\frac{m^5 y^2}{8192 \pi^4 F^4}
\left[ (20 \pi^2 - 14) + y^2 (45 - 18\pi^2-48\log(y)+144\log^2(y))
\right]\ , \\
\sigma_{2d}^{\rm PCB} =& \frac{3 g^4 m^5 y^2}{32768 \pi^4 F^4}
\left[
    526+20\pi^2-480\log(y)-288\log^2(y)
    +72\pi y(1+\log(64) \right.\notag \\  & \left.+6\log(y))
    +y^2(-291+190\pi^2 +1488\log(y)-240 \log^2(y))
\right]
\ , \\
\sigma_{2e}^{\rm PCB}=&\,\sigma_{2f}^{\rm PCB}=
\frac{ g^2 m^5 y^2}{8192 \pi ^4 F^4}
\left[4\pi^2-310
    +24\pi y(1-\log(64)-6\log(y))
    -y^2 (69\right.\notag \\  & \left.-10\pi^2+384 \log(y) +240\log^2(y))
\right]\ , \\
\sigma_{2g}^{\rm PCB}=&\,\sigma_{2h}^{\rm PCB}
=\frac{g^2 m^5 y^2}{3072 \pi ^4 F^4}
\left[
\left(6+\pi^2+12\log(y)+12\log^2(y)\right)
+y^2 \left(30+2\pi^2 \right.\right.\notag\\ &\left.\left. -12\log(y)+24\log^2(y)\right)
\right]
\ , \\
\sigma_{2j}^{\rm PCB}=&-\frac{g^2 m^5 y^2}{3072 \pi ^4 F^4}
\left[
12+2\pi^2+24\log(y)+24\log^2(y)
+y^2\left(105+7\pi^2-42\log(y)\right.\right. \nonumber \\&\left.\left.+84\log^2(y)\right)
\right]
\ , \\
\sigma_{2i}^{\rm PCB}=&\,\sigma_{2k}^{\rm PCB}=\sigma_{2l}^{\rm PCB}=0\ . 
\end{align}

\bibliographystyle{JHEP}
\bibliography{refs.bib}
\end{document}